\documentclass{article} 
\usepackage{iclr2027_conference,times}

\usepackage{amsmath,amsfonts,bm}

\def\eqref#1{equation~\ref{#1}}

\def\1{\bm{1}}

\DeclareMathAlphabet{\mathsfit}{\encodingdefault}{\sfdefault}{m}{sl}
\SetMathAlphabet{\mathsfit}{bold}{\encodingdefault}{\sfdefault}{bx}{n}

\usepackage{booktabs}
\usepackage{longtable}
\usepackage{multirow}
\usepackage[toc,page]{appendix}
\usepackage[table]{xcolor}
\usepackage{hyperref}
\usepackage{url}
\usepackage{graphicx}
\usepackage{etoc}
\usepackage{titletoc}
\usepackage[table]{xcolor}
\usepackage{booktabs}
\usepackage{titletoc}
\usepackage{tabularx}
\usepackage{amsmath}
\usepackage{amsthm}
\usepackage{pifont}
\usepackage{seqsplit} 
\usepackage{fontawesome5}

\newtheorem{theorem}{Theorem}
\newtheorem{lemma}{Lemma}
\newtheorem{proposition}{Proposition}
\newtheorem{corollary}{Corollary}

\theoremstyle{remark}
\newtheorem{remark}{Remark}
\usepackage{amsmath,amssymb,amsthm}

\definecolor{reda}{RGB}{192,0,0}
\hypersetup{
	colorlinks   = true,
	urlcolor     = blue,
	linkcolor    = reda,
	citecolor   = blue
}

\definecolor{AcademicGray}{HTML}{F2F2F2}
\definecolor{AcademicBlue}{HTML}{EAF2F8}
\definecolor{AcademicBlueGray}{HTML}{E8EEF3}
\definecolor{AcademicTeal}{HTML}{E8F3F1}
\definecolor{AcademicBeige}{HTML}{F7F1E8}
\definecolor{AcademicPurple}{HTML}{F0EDF5}

\iclrfinalcopy

\title{DG-HCA: Dual-Granularity Hierarchical Credit Assignment for  Generative Recommendation}

\author{Yuqi Lu$^1$\quad Jiayuan Ma$^1$\quad Jiajun Sun$^1$\quad  Chenrui Wang$^1$\quad  Jianrui Shi$^1$\quad Jing Li$^1$\textsuperscript{\faEnvelope[regular]}\\
  $^1$Harbin Institute of Technology, Shenzhen, China\\
  \texttt{luyuqi\_rick@163.com} \quad \texttt{jingli.phd@hotmail.com}  \\
}

\begin{document}

\maketitle

\begin{abstract}
Generative recommendation with explicit reasoning typically relies on sequence-level reinforcement learning, where a single outcome-level advantage is broadcast to all tokens in a rollout. However, for hierarchical Semantic IDs (SIDs), such coarse-grained supervision can induce conflicting credit signals: incorrect suffix decisions may be reinforced by positive advantages, while correct prefix decisions may be suppressed by negative ones. To address this issue, we propose \textbf{DG-HCA}, a Dual-Granularity Hierarchical Credit Assignment framework for reasoning-based generative recommendation. DG-HCA grounds policy optimization in retrieval feedback from Constrained Beam Search and decomposes credit at two complementary granularities. At the reasoning-trajectory level, Ranking-Driven Reasoning Credit evaluates trajectories according to their retrieval quality. At the SID-action level, Target-Path SID Credit performs relative credit assignment over hierarchical decisions along the ground-truth path, while Target-Path Recovery provides additional supervision when Beam Search deviates from the target SID. Extensive experiments on three public Amazon datasets demonstrate that DG-HCA achieves competitive recommendation performance and obtains the best NDCG@10 on all three datasets. Ablation studies further verify the effectiveness of SID-level credit assignment and Target-Path Recovery. These results highlight the importance of aligning reinforcement-learning credit with the structured generation process in reasoning-based generative recommendation. The codebase is available at \url{https://github.com/happystander/DG-HCA--official}.
\let\thefootnote\relax\footnotetext{\faEnvelope[regular]~Corresponding author.}
\end{abstract}

\setcounter{tocdepth}{-1}
\section{Introduction}
In recent years, with the continual improvement in the semantic understanding and reasoning capabilities~\citep{zhou2025onerec,liu2025onerec,he2026reasoning,team2026onereason,wei2022chain} of small-scale foundation models, Generative Recommendation~\citep{wang2023generative,Bao_2023} has emerged as an important research direction in recommender systems. Its core idea is to quantize the semantic information of items into compact sequences of discrete identifiers, referred to as Semantic IDs (SIDs)~\citep{hou2025generating}, and to fine-tune language models to capture the semantics encoded by these discrete tokens~\citep{rajput2023recommender,wang2024learnable}. In this way, conventional recommendation tasks can be unified under an autoregressive generation framework over the SID space. Compared with traditional retrieval-and-ranking paradigms~\citep{tang2018personalized,hidasi2015session,kang2018self}, Generative Recommendation provides a more direct mechanism for leveraging the semantic knowledge and generalization capabilities already acquired by foundation models.

Existing approaches~\citep{zhou2025onerec,yang2026reasoning,tang2026think,zheng2024adaptinglargelanguagemodels,wang2024eagertwostreamgenerativerecommender} can be broadly categorized into two paradigms according to their inference processes. The first directly generates the SID of a candidate item, whereas the second first produces a reasoning trajectory conditioned on the user's historical interactions and subsequently generates the target SID. The latter can be further divided into \textbf{Explicit Textual Reasoning} and \textbf{Latent Reasoning}. Explicit Textual Reasoning provides better interpretability and controllability, but typically incurs a substantially longer generation process. In contrast, Latent Reasoning performs reasoning within the hidden representation space~\citep{zheng2026recgpt,zhang2026reinforced}, resulting in more compact reasoning trajectories, while making the reasoning process difficult to interpret or explicitly control. In this work, we primarily focus on Generative Recommendation under the Explicit Textual Reasoning paradigm.

Current Generative Recommendation methods~\citep{he2026reasoning,kong2025minionerec} typically adopt a two-stage post-training pipeline. In the first stage, Supervised Fine-Tuning (SFT) is employed to align the SID space with the natural-language representation space while distilling knowledge from a teacher model. In the second stage, Reinforcement Learning (RL) is further applied to optimize recommendation performance, among which Group Relative Policy Optimization (GRPO)~\citep{shao2024deepseekmath} has been widely adopted. Although GRPO has demonstrated strong performance in tasks such as mathematical reasoning~\citep{ahn2024large} and code generation~\citep{jiang2026survey,wang2023review}, its application to Generative Recommendation still faces two prominent challenges~\citep{zheng2026sapo,yu2026dapo}. First, recommendation rewards are typically sparse, causing a large fraction of rollouts within the same group to receive identical rewards or even zero-valued advantages, which can lead to unstable optimization, particularly in the later stages of training. Second, GRPO broadcasts an outcome-level advantage uniformly to the entire generated sequence, making it unable to distinguish the actual contribution of individual tokens to the final recommendation outcome.

This limitation becomes particularly pronounced for hierarchical SIDs. Consider a target SID represented as $(+,+,+)$. Suppose that, within the same group, a wrong-suffix sample $(+,+,-)$ receives a positive advantage, whereas a correct-prefix sample $(+,-,-)$ receives a negative advantage. Under sequence-level credit assignment, these two cases induce two types of conflicting optimization signals. For the wrong-suffix sample, the erroneous token at the final hierarchy level is incorrectly reinforced by the positive advantage. Conversely, for the correct-prefix sample, the correctly generated token at the first hierarchy level is undesirably suppressed by the negative advantage. To quantify this phenomenon, we randomly sample 5k training instances from each of three Amazon public datasets~\citep{ni2019justifying}---Video Games, Office Products, and Industrial and Scientific---and analyze the advantages observed during training. Our empirical results reveal a substantial number of such \textbf{Credit Assignment Conflicts}, suggesting that sequence-level advantages provide inaccurate supervision for token-level decisions in hierarchical SID generation.
\begin{figure}[t]
    \centering
    \includegraphics[width=\linewidth]{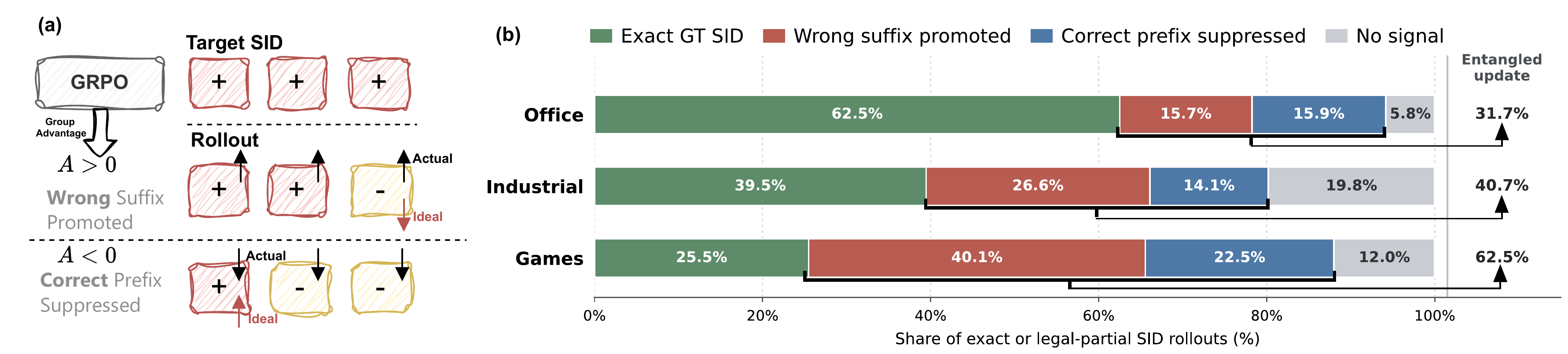}
    \caption{\textbf{(a)} A detailed illustration of the Credit Assignment Conflicts phenomenon.
\textbf{(b)} The prevalence of Credit Assignment Conflicts across three open-source datasets. Notably, Office exhibits a lower incidence of Credit Assignment Conflicts, and this trend is consistent with the model's relative recommendation performance across the three datasets reported in the  experimental results.}
    \label{fig:motivation}
\end{figure}

\section{Related Work}
\textbf{Semantic ID-based Generative Recommendation.} Generative recommendation reformulates the conventional candidate retrieval and ranking pipeline as an autoregressive sequence generation problem. In this paradigm, Semantic IDs represent items as compact, hierarchical sequences of discrete tokens, providing an effective interface that bridges the semantic understanding capabilities of language models and the discrete item space. TIGER~\citep{rajput2023recommender} systematically introduced hierarchical SIDs into generative retrieval, while subsequent methods such as LETTER~\citep{wang2024learnable} and ETEGRec~\citep{liu2025generative} further enhanced the suitability of SIDs for recommendation by improving semantic--collaborative information integration and enabling end-to-end item tokenization. OneRec~\citep{deng2025onerec} unifies retrieval and ranking within a single generative model and further improves generation quality through preference alignment. MiniOneRec~\citep{kong2025minionerec}, in turn, establishes an open-source training framework that covers SID construction, supervised fine-tuning, and recommendation-oriented reinforcement learning (RL). Building on these advances, OneRec-Think~\citep{liu2025onerec}, SIDReasoner~\citep{he2026reasoning}, and related approaches further incorporate explicit reasoning into SID generation. Through semantic alignment, reasoning activation, and reinforcement learning, these methods enable the model to explicitly model user interests and preferences before generating the target item.

\textbf{Reinforcement Learning for Generative Recommendation.} 
As generative recommendation advances from supervised learning to the post-training stage, GRPO and its variants have increasingly been adopted to optimize recommendation objectives that are difficult to capture directly through maximum-likelihood estimation. MiniOneRec combines constrained decoding with hybrid rewards for recommendation-oriented reinforcement learning (RL), while SIDReasoner employs outcome-driven GRPO to optimize recommendation reasoning trajectories based on the final SID prediction outcomes. To better accommodate the structured outputs inherent to recommendation tasks, Rank-GRPO~\citep{zhu2026rank} treats individual ranks within a recommendation list as optimization units, whereas OneRec-Think introduces beam-based feedback to make reinforcement learning signals more closely aligned with Top-$K$ recommendation performance. More recent studies have begun to explicitly account for the hierarchical structure of SIDs. SAPO~\citep{zheng2026sapo} groups each reasoning block with its corresponding SID token into a single optimization step; Sibling-GRPO~\citep{jiang2026spend} in V-STAR performs relative optimization over sibling actions that share the same parent node; and HCGRec~\citep{zhang2026hcgrec} alleviates zero-advantage groups on challenging samples through target-prefix prompting. Overall, reinforcement learning for recommendation is progressively shifting from sequence-level outcome optimization toward fine-grained credit assignment tailored to ranked recommendation lists, hierarchical SID structures, and the underlying search process. Following this line of research, we further investigate credit alignment among reasoning trajectories, hierarchical SID decisions, and feedback from actual retrieval outcomes.

\section{Methodology}
\subsection{Framework Overview}
Our training framework consists of three stages, with the optimization objective progressively transitioning from SID--Language Alignment and Recommendation Reasoning-Mode Guidance to Fine-Grained Hierarchical Credit Assignment. Let an SID consist of $D$ hierarchical tokens, denoted as $y=(y_1,\ldots,y_D)$. The method described below is applicable to SIDs of arbitrary depth $D\geq3$.

\textbf{Stage 1: SID--Language Alignment.} We employ RQ-VAE~\citep{lee2022autoregressiveimagegenerationusing} to discretize item semantic representations into hierarchical SIDs. We then establish fine-grained alignment between SID tokens and the language space through recommendation-oriented multi-task supervised fine-tuning (SFT) and teacher-driven knowledge augmentation.

\textbf{Stage 2: Reasoning-Mode Guidance.} After SID--language alignment, we apply GRPO to initially reinforce the recommendation paradigm of reasoning before generating the target SID, thereby encouraging the model to develop stable and coherent recommendation reasoning trajectories.

\textbf{Stage 3: Dual-Granularity Hierarchical Credit Assignment (DG-HCA).} We employ constrained Beam Search consistent with the inference procedure used at test time to obtain retrieval-grounded feedback, and perform credit assignment at two complementary granularities: the reasoning trajectory and hierarchical SID actions.

\subsection{SID-Language Alignment}
Given the textual metadata $t_i$ of item $i$, we first encode it into a continuous semantic representation $\mathbf z_i\in\mathbb R^{d_{\mathrm{emb}}}$ using a pre-trained text encoder. RQ-VAE~\citep{lee2022autoregressiveimagegenerationusing} then performs hierarchical residual quantization with $D$ codebooks, where $\mathcal C^{(d)}=\{\mathbf e_m^{(d)}\}_{m=1}^{M}$ denotes the codebook at level $d$. Let $\mathbf r_i^{(0)}=\mathbf z_i$. The code assignment and residual update at level $d$ are given by
\begin{equation}
c_i^{(d)}=\arg\min_m
\left\|\mathbf r_i^{(d-1)}-\mathbf e_m^{(d)}\right\|_2^2,
\qquad
\mathbf r_i^{(d)}
=
\mathbf r_i^{(d-1)}-\mathbf e_{c_i^{(d)}}^{(d)}.
\end{equation}

Each code index $c_i^{(d)}$ is mapped to a level-specific SID token $y_i^{(d)}$, yielding
$\operatorname{SID}(i)=(y_i^{(1)},\ldots,y_i^{(D)})$,
with reconstruction
$\hat{\mathbf z}_i=\sum_{d=1}^{D}\mathbf e_{c_i^{(d)}}^{(d)}
=\mathbf z_i-\mathbf r_i^{(D)}$.
RQ-VAE is optimized by
\begin{equation}
\begin{aligned}
\mathcal L_{\mathrm{RQ}}
=&\;
\|\mathbf z_i-\hat{\mathbf z}_i\|_2^2
+\sum_{d=1}^{D}\Big[
\|\operatorname{sg}[\mathbf r_i^{(d-1)}]
-\mathbf e_{c_i^{(d)}}^{(d)}\|_2^2 \\
&\qquad
+\beta_{\mathrm{com}}
\|\mathbf r_i^{(d-1)}
-\operatorname{sg}[\mathbf e_{c_i^{(d)}}^{(d)}]\|_2^2
\Big].
\end{aligned}
\end{equation}

where \(\operatorname{sg}[\cdot]\) denotes the stop-gradient operator and \(\beta_{\mathrm{com}}>0\) controls the commitment loss. After training, the resulting SID tokens are added to the item-token vocabulary of the generative model, followed by recommendation-oriented multi-task supervised fine-tuning (SFT) and teacher-guided knowledge augmentation to further align the SID and language spaces.

\subsection{Reasoning-Mode Guidance}
Given a user history $\mathcal H$, the model first generates a reasoning trajectory $\tau$ and then predicts the target SID $y=(y_1,\ldots,y_D)$. For the same user history, the old policy $\pi_{\theta_{\mathrm{old}}}$ samples $G$ rollouts, each denoted as $o_g=\tau_g\circ y_g$. Each rollout receives an outcome-level reward based on the ground-truth SID $y^*$, from which the group-normalized advantage $\hat A_g$ is computed.

The objective of Stage 2 is to establish a stable recommendation reasoning pattern through online outcome feedback. Accordingly, all tokens within the same rollout share the sequence-level advantage $\hat A_g$. The detailed reward formulation and GRPO objective are provided in Appendix~\ref{sec:GRPO_guidance}. However, this coarse-grained credit assignment cannot distinguish the contributions of a correct prefix from those of an incorrect suffix, motivating the hierarchical credit assignment introduced in Stage~3.

\begin{figure}[t]
    \centering
    \includegraphics[width=\linewidth]{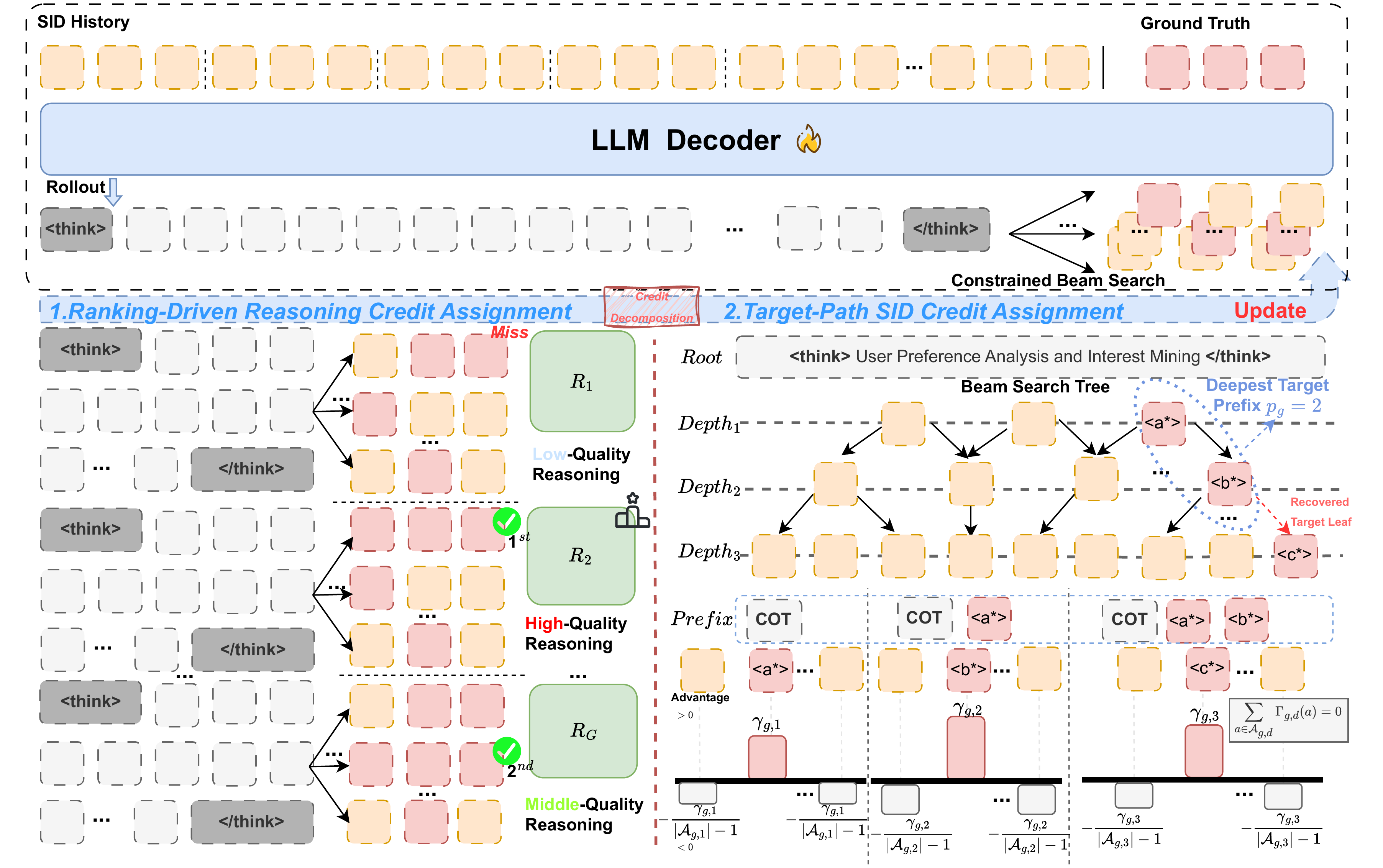}
    \caption{
Overview of \textbf{DG-HCA}. Retrieval feedback from Constrained Beam Search is decomposed into Ranking-Driven Reasoning Credit for reasoning trajectories and Target-Path SID Credit for hierarchical SID decisions. Target-Path Recovery further provides supervision when Beam Search deviates from the ground-truth SID path.
}
    \label{fig:main}
\end{figure}

\subsection{Dual-Granularity Hierarchical Credit Assignment}
Let the recommendation training set be
$\mathcal D_{\mathrm{rec}}=\{(\mathcal H_n,y_n^*)\}_{n=1}^{N}$,
where $y_n^*=(y_{n,1}^*,\ldots,y_{n,D}^*)$ denotes the target SID.
We focus on a single training instance and omit the sample index $n$ for simplicity.
For the $g$-th reasoning trajectory sampled from the old policy, we perform Beam Search constrained to valid SIDs:
\begin{equation}
\label{eq:3}
\tau_g\sim\pi_{\theta_{\mathrm{old}}}(\cdot\mid\mathcal H),\qquad
\mathcal B_g
=
\operatorname{Beam}_{B}
(\pi_{\theta_{\mathrm{old}}};\mathcal H,\tau_g)
=
(\tilde y_{g,1},\ldots,\tilde y_{g,B_g}),
\quad B_g\le B.
\end{equation}
Here, $g\in\{1,\ldots,G\}$ indexes the sampled reasoning trajectories, while
$j\in\{1,\ldots,B_g\}$ indexes the ranked Beam candidates.
DG-HCA decomposes retrieval feedback into two complementary levels of credit:
CoT Credit measures the retrieval quality associated with different reasoning trajectories, whereas
SID Credit attributes credit to individual hierarchical decisions along the target SID path.

\subsubsection{Ranking-Driven Reasoning Credit Assignment}
Define the rank discount as $\omega(r)= \frac{1}{\log_2(r+1)} $. 
For a candidate $\tilde y$, let
$m(\tilde y,y^*)=\max\{h\in\{0,\ldots,D\}:\tilde y_{1:h}=y_{1:h}^*\}$
denote the length of its longest common prefix with the target SID.
For a non-exact match, we define the hierarchical prefix score as
$\psi(\tilde y,y^*)=\mathbf 1[m(\tilde y,y^*)>0]2^{m(\tilde y,y^*)-D}$.

If the target SID $y^*$ appears in $\mathcal B_g$ at rank $r_g$, the reward for the $g$-th reasoning trajectory is
\begin{equation}
\label{eq:rg}
R_g=
\begin{cases}
R_{\mathrm{inv}}, & \tau_g\text{ is invalid},\\
\omega(r_g), & y^*\in\mathcal B_g,\\
\omega(B)\displaystyle\max_{1\le j\le B_g}
\left[\psi(\tilde y_{g,j},y^*)\omega(j)\right],
& y^*\notin\mathcal B_g,
\end{cases}
\end{equation}
where $R_{\mathrm{inv}}<0$.
Since any non-exact match satisfies $\psi(\tilde y,y^*)\le 1/2$, its prefix-based reward is strictly lower than that of an exact Top-$B$ hit and therefore serves only as an auxiliary signal to alleviate reward sparsity.
For the $G$ trajectories sampled for the same user history, let $\mu_R$ and $\sigma_R$ denote the mean and standard deviation of their rewards.
The CoT advantage is then
$A_g= \frac{(R_g-\mu_R)}{(\sigma_R+\varepsilon_R)}$
and is shared by all CoT tokens in $\tau_g$.

\subsubsection{Target-Path SID Credit Assignment }    
CoT Credit captures the overall quality of different reasoning trajectories but cannot localize hierarchical errors within an SID. To enable fine-grained credit assignment, we construct local action groups along the target path and perform relative optimization within each group. For the $g$-th trajectory, we define the deepest target-prefix depth covered by Beam Search as
$p_g=\max\{h\in\{0,\ldots,D\}:\exists j,\tilde y_{g,j,1:h}=y_{1:h}^*\}$.
For each $d\le p_g$, we construct a sibling action set only under the target parent state $y_{<d}^*$:
\begin{equation}
\label{eq:5}
\mathcal A_{g,d}
=
\operatorname{Unique}
\left\{
\tilde y_{g,j,d}:
\tilde y_{g,j,<d}=y_{<d}^*
\right\},
\qquad
a_{g,d}^*=y_d^*.
\end{equation}
Local groups containing fewer than two unique actions are excluded from relative optimization.

\textbf{Target-Path Recovery.}
When $p_g<D$, Beam Search first departs from the target path at depth $d=p_g+1$. We introduce the remaining target suffix as a recovery action $a_{g,d}^*=y_{d:D}^*$ and group it with the suffixes explored by Beam Search under the same target parent state:
\begin{equation}
\label{eq:6}
\mathcal A_{g,d}
=
\{y_{d:D}^*\}
\cup
\operatorname{Unique}
\left\{
\tilde y_{g,j,d:D}:
\tilde y_{g,j,<d}=y_{<d}^*
\right\}.
\end{equation}
The recovery action is used only for policy optimization and is neither inserted back into the Beam nor allowed to alter the original retrieval results. If the resulting local group contains only the target action, the group is skipped.

\textbf{Prefix Support.}
Beam evidence is used to scale the credit assigned to each action, while the sign of the credit is determined independently. For a target action already covered by the Beam, i.e., $d\le p_g$, let
$r_{g,d}=\min\{j:\tilde y_{g,j,1:d}=y_{1:d}^*\}$
denote the highest-ranked occurrence of the target prefix $y_{1:d}^*$. We use $\omega(r_{g,d})$ as the corresponding action evidence. For recovery actions, we additionally quantify the aggregate Beam support for a target prefix. For any $1\le h\le D-1$, define the support set
$\mathcal S_{g,h}=\{j:\tilde y_{g,j,1:h}=y_{1:h}^*\}$
and its cardinality $n_{g,h}=|\mathcal S_{g,h}|$. The corresponding prefix-support score is
\begin{equation}
\label{eq:7}
q_{g,h}
=
\begin{cases}
\displaystyle
\operatorname{clip}_{[0,1]}
\left[
\frac{
1-e^{-\frac{n_{g,h}}{\kappa}}
}{
1-e^{-\frac{B}{\kappa}}
}
\cdot
\frac{
\sum_{j\in\mathcal S_{g,h}}\omega(j)
}{
n_{g,h}
}
\right],
& n_{g,h}>0, \\[3mm]
0,
& n_{g,h}=0.
\end{cases}
\end{equation}
Here, $\kappa>0$ controls the saturation rate with respect to the support count. The first factor captures the coverage of the target prefix within the Beam, while the second measures the ranking quality of the supporting candidates. The maximum Beam width $B$ calibrates the evidence scale consistently across different rollouts.

Accordingly, the Beam evidence for a target action already covered by the Beam is defined as
$e_{g,d}=\omega(r_{g,d})$ for $d\le p_g$.
For a recovery action at depth $d=p_g+1$, when $p_g=0$, the full-target recovery receives no Beam evidence and we set $e_{g,1}=0$. When $1\le p_g\le D-2$, the recovery action uses the rank evidence of its deepest covered target prefix, and we set
$e_{g,p_g+1}=\omega(r_{g,p_g})$.
When $p_g=D-1$, only the final SID level remains to be recovered, and we use the aggregate support of the $(D-1)$-level target prefix by setting
$e_{g,D}=q_{g,D-1}$.
When $p_g=D$, the target SID has already been fully covered by the Beam and no recovery action is constructed.

We further define the credit magnitude as
$\gamma_{g,d}=A_{\max}[w_{\min}+(w_{\max}-w_{\min})e_{g,d}]$,
where $A_{\max}>0$ and $0\le w_{\min}\le w_{\max}\le1$. The local SID Credit is defined as
\begin{equation}
\label{eq:8}
\Gamma_{g,d}(a)
=
\begin{cases}
\gamma_{g,d},
& a=a_{g,d}^*, \\[1mm]
-\displaystyle
\frac{
\gamma_{g,d}
}{
|\mathcal A_{g,d}|-1
},
& a\ne a_{g,d}^*,
\end{cases}
\qquad
\sum_{a\in\mathcal A_{g,d}}
\Gamma_{g,d}(a)
=
0.
\end{equation}
The target action receives positive credit, while the competing actions equally share a total negative credit of the same magnitude. This zero-sum design normalizes the credit budget across local action groups, preventing groups with more competing actions from receiving disproportionately large negative supervision.

\subsubsection{Joint Optimization}
For CoT tokens, we use the standard importance ratio
$\rho_{g,t}=
\frac{
\pi_\theta(\tau_{g,t}\mid\mathcal H,\tau_{g,<t})
}{
\pi_{\theta_{\mathrm{old}}}(\tau_{g,t}\mid\mathcal H,\tau_{g,<t})
}$.
For an SID action starting at depth $d$, let
$x_{g,d}=(\mathcal H,\tau_g,y_{<d}^*)$
denote its conditioning context.
Since a recovery action may span multiple SID tokens, we define the length-normalized action log-probability as
$\ell_\theta(a\mid x)=
\frac{\log\pi_\theta(a\mid x)}{|a|}$,
with the corresponding policy ratio
$\rho_{g,d}(a)=
\exp[\ell_\theta(a\mid x_{g,d})-\ell_{\mathrm{old}}(a\mid x_{g,d})]$.

For both positive and negative credit, we adopt the following clipped surrogate:
\begin{equation}
\label{eq:9}
\Phi(\rho,A)
=
\min\!\left(
\rho A,
\operatorname{clip}(\rho,1-\epsilon,1+\epsilon)A
\right).
\end{equation}
This objective optimizes credits of different signs under a unified clipping formulation, thereby maintaining a consistent form of policy update.


Let $\mathcal V_g$ denote the set of starting depths of valid SID action groups in the $g$-th trajectory, and let $\lambda_d\ge0$ be the base weight for depth $d$.
For a standard single-level action, we set $\lambda_{g,d}=\lambda_d$; for a recovery suffix starting at depth $d$, we instead set
$\lambda_{g,d}=\sum_{r=d}^{D}\lambda_r$.
The optimization objective is
\begin{equation}
\label{eq:10}
\begin{aligned}
\mathcal L_{\mathrm{DG\text{-}HCA}}
=&-\mathbb E_{g,t}
\left[
\Phi(\rho_{g,t},A_g)
\right] -\eta\,\mathbb E_g
\left[
\sum_{d\in\mathcal V_g}
\lambda_{g,d}
\sum_{a\in\mathcal A_{g,d}}
\Phi\!\left(
\rho_{g,d}(a),
\Gamma_{g,d}(a)
\right)
\right] \\
&+\beta_{\mathrm{KL}}
D_{\mathrm{KL}}
(\pi_\theta\|\pi_{\mathrm{ref}}).
\end{aligned}
\end{equation}

Here, $\eta$ controls the relative weight of the SID branch with respect to the CoT branch, while $\beta_{\mathrm{KL}}$ controls KL regularization toward the reference policy.
$A_g$ provides reasoning-level credit, whereas $\Gamma_{g,d}(a)$ provides hierarchical SID-level credit.
DG-HCA leaves the Beam Search procedure at inference time unchanged; instead, during training, it attributes the final retrieval feedback separately to the reasoning trajectory and to hierarchical decisions along the target SID path.

\section{Experiments}

We report training and evaluation results on public datasets, experimental settings, and findings. Thinking mode is used unless otherwise specified.

\textbf{Datasets.} Following SIDReasoner's construction protocol~\citep{he2026reasoning}, we use three public Amazon datasets~\citep{ni2019justifying}: Video Games (Games), Office Products (Office), and Industrial and Scientific (Industrial). We remove training samples with fewer than five historical user interactions and order interaction histories chronologically. For fair comparison, initial fine-tuning uses SIDReasoner's SID--Language multi-task alignment and general reasoning knowledge data, with identical training, validation, and test splits.

\textbf{Evaluation and Metrics.} Following prior work~\citep{bao2023bistepgroundingparadigmlarge,bao-etal-2024-decoding,chen2024softmaxdirectpreferenceoptimization}, the model generates reasoning trajectories before retrieving candidate SIDs via Constrained Beam Search. Samples whose reasoning does not terminate within the maximum generation length count as ground-truth item retrieval failures. We report Recall@$K$ and NDCG@$K$, where $K\in\{5,10\}$.

\textbf{Baselines.} We compare against three categories: (1) conventional discriminative sequential recommenders: Caser~\citep{tang2018personalized}, GRU4Rec~\citep{hidasi2015session}, and SASRec~\citep{kang2018self}; (2) generative recommenders: TIGER~\citep{rajput2023recommender}, HSTU~\citep{zhai2024actionsspeaklouderwords}, LETTER~\citep{wang2024learnable}, and LC-Rec~\citep{zheng2024adaptinglargelanguagemodels}; (3) generative recommenders with explicit or implicit reasoning: ReaRec~\citep{tang2026think}, R$^2$ec~\citep{you2025r2eclargerecommendermodels}, SIDReasoner~\citep{he2026reasoning}, OneRec-Think~\citep{liu2025onerec}, and SAPO~\citep{zheng2026sapo}.

\textbf{Implementation Details.} All experiments involving LLMs use \textit{Qwen3-1.7B}~\citep{yang2025qwen3technicalreport} as the backbone, extending its vocabulary with randomly initialized SID tokens. SID depth is $D=3$. Stage~1 uses alignment data for 10 epochs; Stage~2 applies GRPO to the full training set for 2 epochs with 16 rollouts per instance; Stage~3 applies DG-HCA for 2 epochs, using 6 rollouts per instance and beam width $B=10$ due to computational constraints.

\subsection{Performance Comparison on Recommendation Task}
\begin{table*}[htbp]
\centering
\caption{Performance comparison on three public datasets. The best and second-best results are highlighted in \textbf{bold} and \underline{underline}. $\dagger$ denotes results directly reported in SAPO~\citep{zheng2026sapo}.}
\label{tab:main_results}
\resizebox{\textwidth}{!}{
\begin{tabular}{lcccccccccccc}
\toprule
\multirow{2}{*}{Method}
& \multicolumn{4}{c}{\textbf{Industrial}}
& \multicolumn{4}{c}{\textbf{Games}}
& \multicolumn{4}{c}{\textbf{Office}} \\
\cmidrule(lr){2-5}
\cmidrule(lr){6-9}
\cmidrule(lr){10-13}
& R@5 & N@5 & R@10 & N@10
& R@5 & N@5 & R@10 & N@10
& R@5 & N@5 & R@10 & N@10 \\

\midrule
\rowcolor{AcademicPurple}
\multicolumn{13}{c}{\normalsize\textbf{Traditional Sequential Recommenders}} \\
\midrule
Caser
& 0.0672 & 0.0541 & 0.0890 & 0.0611
& 0.0354 & 0.0201 & 0.0681 & 0.0316
& 0.0872 & 0.0663 & 0.1108 & 0.0738 \\

GRU4Rec
& 0.0784 & 0.0593 & 0.1011 & 0.0663
& 0.0356 & 0.0184 & 0.0579 & 0.0256
& 0.0729 & 0.0521 & 0.0987 & 0.0609 \\

SASRec
& 0.0843 & 0.0720 & 0.1024 & 0.0776
& 0.0462 & 0.0301 & 0.0735 & 0.0397
& 0.0981 & 0.0812 & 0.1147 & 0.0868 \\

\midrule
\rowcolor{AcademicBeige}
\multicolumn{13}{c}{\normalsize\textbf{Generative Recommenders without Reasoning}} \\
\midrule
TIGER
& 0.1006 & 0.0818 & 0.1324 & 0.0917
& 0.0537 & 0.0351 & 0.0778 & 0.0425
& 0.1209 & 0.0979 & 0.1419 & 0.1052 \\

HSTU
& 0.1035 & 0.0861 & 0.1158 & 0.0903
& 0.0546 & 0.0408 & 0.0729 & 0.0465
& 0.1224 & 0.1071 & 0.1392 & 0.1122 \\

LETTER
& 0.1107 & 0.0883 & 0.1369 & 0.0966
& 0.0383 & 0.0261 & 0.0647 & 0.0341
& 0.1306 & 0.1079 & 0.1555 & 0.1153 \\

LC-Rec
& 0.0863 & 0.0547 & 0.1332 & 0.0712
& 0.0409 & 0.0260 & 0.0896 & 0.0432
& 0.1028 & 0.0757 & 0.1440 & 0.0887 \\

\midrule
\rowcolor{AcademicBlueGray}
\multicolumn{13}{c}{\normalsize\textbf{Reasoning-based Generative Recommenders}} \\
\midrule
ReaRec
& 0.0919 & 0.0804 & 0.1197 & 0.0891
& 0.0529 & 0.0408 & 0.0821 & 0.0509
& 0.1152 & 0.1033 & 0.1378 & 0.1103 \\

R$^2$ec
& 0.0899 & 0.0817 & 0.1247 & 0.0921
& \underline{0.0636} & 0.0372 & 0.0941 & 0.0478
& 0.1114 & 0.0916 & 0.1509 & 0.1041 \\

SIDReasoner
& 0.1074 & 0.0890 & \underline{0.1465} & \underline{0.1016}
& 0.0568 & 0.0371 & 0.0917 & 0.0482
& 0.1320 & 0.1082 & 0.1627 & 0.1188 \\

OneRec-Think$^\dagger$
& 0.0464 & 0.0398 & 0.0520 & 0.0416
& 0.0413 & 0.0296 & 0.0575 & 0.0349
& 0.1353 & 0.1107 & 0.1506 & 0.1166 \\

SAPO$^\dagger$
& \textbf{0.1176} & \textbf{0.0931} & 0.1416 & 0.1012
& 0.0620 & \underline{0.0413} & \underline{0.0986} & \underline{0.0529}
& \underline{0.1362} & \underline{0.1141} & \underline{0.1643} & \underline{0.1245} \\

\midrule
\rowcolor{gray!15}
DG-HCA\textbf{(Ours)}
& \underline{0.1125} & \underline{0.0899} & \textbf{0.1524} & \textbf{0.1026}
& \textbf{0.0741} & \textbf{0.0458} & \textbf{0.1097} & \textbf{0.0572}
& \textbf{0.1377} & \textbf{0.1153} & \textbf{0.1685} & \textbf{0.1257} \\

\bottomrule
\end{tabular}
}
\end{table*}

We compare our method against 12 baseline methods on three datasets, with the results reported in Table~\ref{tab:main_results}. Overall, generative recommendation methods consistently outperform conventional discriminative recommenders, demonstrating the effectiveness of the generative paradigm for recommendation. Moreover, our method outperforms existing baselines on the majority of evaluation metrics and achieves the best NDCG@$10$ performance across all three public datasets. These results indicate that DG-HCA can effectively exploit retrieval feedback through semi-online fine-tuning, enabling the model to further improve its retrieval capability beyond that achieved by standard post-training objectives.

\subsection{Ablation Study}

To evaluate the effectiveness of each component, we report the test-set performance after all three training stages and conduct a dedicated ablation study on the components of DG-HCA in Stage~3. We consider three variants. \textbf{A1} performs credit assignment only for CoT while removing SID-level credit assignment. \textbf{A2} retains credit assignment for both CoT and SID decisions but disables both Target-Path Recovery and Beam-evidence modulation, i.e., setting $\gamma_{g,d}=A_{\max}$. \textbf{A3} disables only Target-Path Recovery.

\begin{table*}[t]
\centering
\caption{Performance comparison across different training stages and ablation variants of DG-HCA.}
\label{tab:ablation_results}
\resizebox{\textwidth}{!}{
\begin{tabular}{ccccccccccccc}
\toprule
\multirow{2}{*}{Method}
& \multicolumn{4}{c}{\textbf{Industrial}}
& \multicolumn{4}{c}{\textbf{Games}}
& \multicolumn{4}{c}{\textbf{Office}} \\
\cmidrule(lr){2-5}
\cmidrule(lr){6-9}
\cmidrule(lr){10-13}
& R@5 & N@5 & R@10 & N@10
& R@5 & N@5 & R@10 & N@10
& R@5 & N@5 & R@10 & N@10 \\
\midrule
\rowcolor{AcademicTeal}
\multicolumn{13}{c}{\small\textbf{Training Stages}} \\
\midrule
Stage~1
& 0.1006 & 0.0801 & 0.1319 & 0.0902
& 0.0464 & 0.0305 & 0.0775 & 0.0405
& 0.1130 & 0.0929 & 0.1379 & 0.1010 \\

Stage~2
& 0.1021 & 0.0810 & 0.1291 & 0.0896
& 0.0562 & 0.0361 & 0.0847 & 0.0453
& 0.1286 & 0.1049 & 0.1521 & 0.1125 \\

Stage~3
& \underline{0.1125} & 0.0899 & \textbf{0.1524} & \textbf{0.1026}
& \textbf{0.0741} & \textbf{0.0458} & \textbf{0.1097} & \textbf{0.0572}
& \textbf{0.1377} & \textbf{0.1153} & \textbf{0.1685} & \textbf{0.1257} \\

\midrule
\rowcolor{AcademicTeal}
\multicolumn{13}{c}{\small\textbf{DG-HCA Ablations}} \\
\midrule
A1
& 0.1094 & 0.0899 & \underline{0.1474} & 0.1020
& 0.0589 & 0.0395 & 0.0936 & 0.0506
& 0.1348 & 0.1096 & 0.1671 & 0.1200 \\

A2
& 0.1101 & \underline{0.0914} & 0.1469 & 0.1021
& 0.0621 & \underline{0.0416} & 0.0949 & 0.0510
& 0.1356 & 0.1097 & 0.1656 & 0.1193 \\

A3
& \textbf{0.1127} & \textbf{0.0922} & 0.1458 & \underline{0.1023}
& \underline{0.0651} & 0.0412 & \underline{0.1008} & \underline{0.0526}
& \underline{0.1363} & \underline{0.1108} & \underline{0.1675} & \underline{0.1209} \\

\bottomrule
\end{tabular}
}
\end{table*}

The results in Table~\ref{tab:ablation_results} show that removing SID-level credit assignment, as in A1, leads to a substantial performance degradation, demonstrating the importance of explicitly attributing credit to hierarchical SID decisions. Reintroducing SID-level credit assignment without Target-Path Recovery improves performance over A1, but still falls short of the complete DG-HCA framework. We further compare model performance across the three training stages and observe consistent improvements across most  evaluation metrics as training progresses. Notably, even the ablated variants of DG-HCA consistently outperform the Stage~2 model, indicating that fine-grained hierarchical credit assignment provides complementary gains beyond reasoning-mode guidance.

\section{Analysis}

\subsection{Dataset Bucketing Analysis}

\begin{figure}[t]
    \centering
    \includegraphics[width=\linewidth]{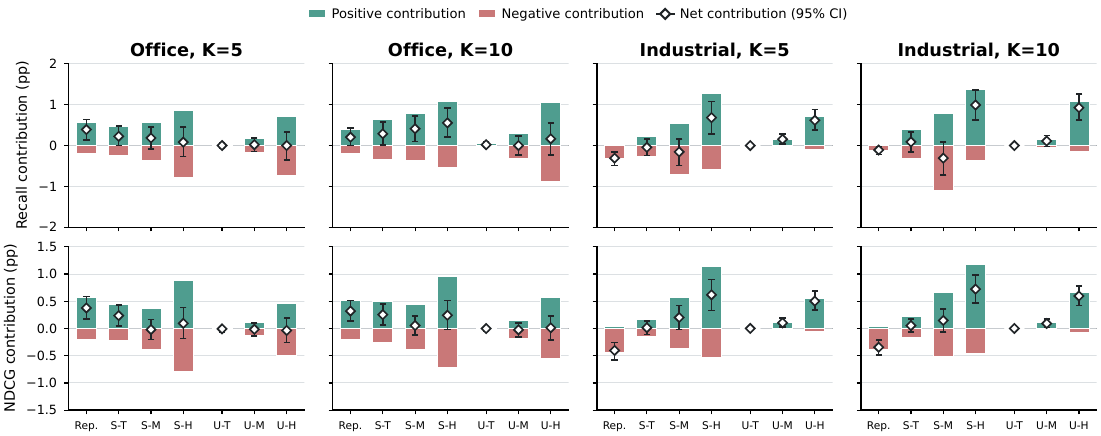}
    \caption{
Comparison of test-set hit outcomes between Stage~3 and Stage~2.
Values denote performance changes in percentage points; green and red indicate positive and negative contributions, respectively.
S/U denote Seen/Unseen target SIDs, T/M/H denote Tail/Middle/Head items, and Repeat(Rep.) indicates that the target item appears in the interaction history.
}
    \label{fig:bucket_analysis}
\end{figure}

To better characterize the recommendation gains introduced by Stage~3, we conduct bucket-wise evaluations on the Office and Industrial test sets. Target items are grouped by whether their first-level SID token appears in the interaction history and by item popularity. As shown in Figure~\ref{fig:bucket_analysis}, Stage~3 achieves relatively consistent gains over Stage~2 across the U-T, U-M, and U-H buckets, suggesting that the Target-Path Recovery mechanism in DG-HCA improves the retrieval of previously unseen items. Nevertheless, performance remains constrained by item popularity: clear improvement among tail items is mainly observed in S-T, while the particularly challenging U-T bucket exhibits only limited gains.

\subsection{Non-thinking Mode Performance}
We further evaluate the checkpoints from all three training stages under the non-thinking mode. Specifically, we disable the thinking mode of \textit{Qwen3-1.7B} by prepending the \texttt{<think></think>} field and subsequently perform Constrained Beam Search. Across all three datasets, we observe that, despite the absence of dedicated training for the non-thinking mode and the resulting train--inference mismatch, recommendation performance continues to improve from Stage~1 to Stage~2 and Stage~3. Moreover, disabling the thinking mode yields better performance on most metrics than enabling it, which is consistent with the phenomenon reported by OneReason~\citep{team2026onereason}. We attribute this observation to the fact that \textit{Qwen3-1.7B} is neither pretrained to understand the semantics of recommendation-specific SIDs nor equipped with the extensive multi-stage, fine-grained semantic alignment objectives adopted by OneReason. Consequently, semantic deviations accumulated during explicit reasoning may adversely affect recommendation accuracy.

\begin{figure}[t]
        \includegraphics[width=\linewidth]{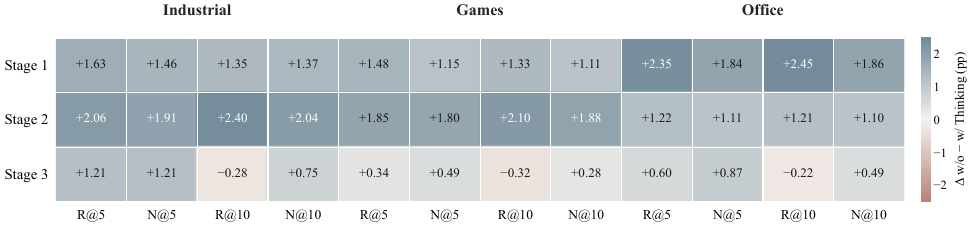}
    \caption{Effect of removing the thinking mode across different training stages.
Each cell reports the performance difference between w/o Thinking and w/ Thinking in percentage points.
Positive values indicate gains from removing Thinking, while negative values favor Thinking.
}
    \label{fig:thinking_ablation}
\end{figure}

Nevertheless, the thinking mode is not intrinsically ineffective. Examining Recall@$K$ with $K=10$ reveals a more nuanced pattern. Under Stage~2, where GRPO is used for reasoning-mode guidance, the thinking mode is outperformed by the non-thinking mode on nearly all metrics. In contrast, Stage~3 with DG-HCA improves recall at larger $K$ through semi-online fine-tuning with retrieval feedback, and the Stage~3 model under the thinking mode achieves competitive Recall@10 performance. These results suggest that GRPO alone is insufficient to fully exploit the benefits of explicit reasoning for recommendation. Instead, GRPO primarily serves to establish the desired reasoning behavior, while subsequent fine-grained optimization is necessary to effectively align reasoning trajectories with recommendation outcomes.

\section{Conclusion}
This work addresses the limitation of sequence-level credit assignment in capturing the contributions of hierarchical SID decisions in generative recommendation. We propose DG-HCA, which enables finer-grained policy optimization by decomposing credit at two complementary granularities---the reasoning-trajectory level and the SID-action level---while grounding the supervision in retrieval feedback from Beam Search. Experiments on the Games, Office, and Industrial datasets demonstrate that DG-HCA achieves competitive recommendation performance and attains the best NDCG@10 on all three datasets. Ablation studies further validate the effectiveness of SID-level credit assignment and Target-Path Recovery. Our results highlight that fine-grained credit assignment aligned with the structured generation process is an important direction for improving explicit-reasoning-based generative recommendation.

\section{Limitations}
Although DG-HCA performs dual-granularity credit assignment at the reasoning-trajectory and SID-action levels, all reasoning tokens within the same trajectory still share a common trajectory-level credit signal. This limitation mainly stems from the lack of sufficiently dense supervision for user-preference reasoning in existing recommendation data, as well as the absence of mature process reward models tailored to the recommendation domain. In future work, we aim to develop finer-grained credit assignment mechanisms for recommendation reasoning trajectories, enabling more precise attribution of individual reasoning steps to final recommendation outcomes.

\section*{Acknowledgements}
This work was supported in part by National Natural Science Foundation of China (62476070, 62521006), Shenzhen Science and Technology Program \seqsplit{(JCYJ20241202123503005, \, ZDSYS20230626091203008,\, KQTD20240729102154066)}, Guangdong Provincial Key Laboratory of Artificial General Intelligence and Large Models (2026B1212010005), Suzhou Science and Technology Program (SYG2025072).

\subsection*{AI use statement}

In this work, we used generative AI tools to assist with language polishing and literature discovery for the Introduction.
All AI-assisted content was manually reviewed and verified by the authors to ensure the correctness of experimental results and citations and to avoid inappropriate reuse of existing text.
The authors take full responsibility for the final content of this paper.

\bibliography{iclr2027_conference}
\bibliographystyle{iclr2027_conference}

\clearpage
\appendix
\addtocontents{toc}{\protect\setcounter{tocdepth}{2}}

\section*{Appendix }
\tableofcontents
\clearpage
\section{Summary of Model Performance}

We use TK to denote that the model operates in thinking mode. Table~\ref{all_exp} summarizes the performance of different training stages and baselines under both Thinking and non-Thinking settings.

\begin{table*}[h]
\centering
\caption{
Performance comparison on three public datasets.
The best and second-best results are highlighted in \textbf{bold} and \underline{underline}, respectively.
$\dagger$ denotes results directly reported in SAPO~\citep{zheng2026sapo}.
}
\label{all_exp}
\resizebox{\textwidth}{!}{
\begin{tabular}{lcccccccccccc}
\toprule
\multirow{2}{*}{Method}
& \multicolumn{4}{c}{\textbf{Industrial}}
& \multicolumn{4}{c}{\textbf{Games}}
& \multicolumn{4}{c}{\textbf{Office}} \\
\cmidrule(lr){2-5}
\cmidrule(lr){6-9}
\cmidrule(lr){10-13}
& R@5 & N@5 & R@10 & N@10
& R@5 & N@5 & R@10 & N@10
& R@5 & N@5 & R@10 & N@10 \\
\midrule

\rowcolor{AcademicPurple}
\multicolumn{13}{c}{\normalsize\textbf{Traditional Sequential Recommenders}} \\
\midrule

Caser
& 0.0672 & 0.0541 & 0.0890 & 0.0611
& 0.0354 & 0.0201 & 0.0681 & 0.0316
& 0.0872 & 0.0663 & 0.1108 & 0.0738 \\

GRU4Rec
& 0.0784 & 0.0593 & 0.1011 & 0.0663
& 0.0356 & 0.0184 & 0.0579 & 0.0256
& 0.0729 & 0.0521 & 0.0987 & 0.0609 \\

SASRec
& 0.0843 & 0.0720 & 0.1024 & 0.0776
& 0.0462 & 0.0301 & 0.0735 & 0.0397
& 0.0981 & 0.0812 & 0.1147 & 0.0868 \\

\midrule
\rowcolor{AcademicBeige}
\multicolumn{13}{c}{\normalsize\textbf{Generative Recommenders without Reasoning}} \\
\midrule
TIGER
& 0.1006 & 0.0818 & 0.1324 & 0.0917
& 0.0537 & 0.0351 & 0.0778 & 0.0425
& 0.1209 & 0.0979 & 0.1419 & 0.1052 \\

HSTU
& 0.1035 & 0.0861 & 0.1158 & 0.0903
& 0.0546 & 0.0408 & 0.0729 & 0.0465
& 0.1224 & 0.1071 & 0.1392 & 0.1122 \\

LETTER
& 0.1107 & 0.0883 & 0.1369 & 0.0966
& 0.0383 & 0.0261 & 0.0647 & 0.0341
& 0.1306 & 0.1079 & 0.1555 & 0.1153 \\

LC-Rec
& 0.0863 & 0.0547 & 0.1332 & 0.0712
& 0.0409 & 0.0260 & 0.0896 & 0.0432
& 0.1028 & 0.0757 & 0.1440 & 0.0887 \\

\midrule
\rowcolor{AcademicBlueGray}
\multicolumn{13}{c}{\normalsize\textbf{Reasoning-based Generative Recommenders}} \\
\midrule
ReaRec
& 0.0919 & 0.0804 & 0.1197 & 0.0891
& 0.0529 & 0.0408 & 0.0821 & 0.0509
& 0.1152 & 0.1033 & 0.1378 & 0.1103 \\

R$^2$ec
& 0.0899 & 0.0817 & 0.1247 & 0.0921
& 0.0636 & 0.0372 & 0.0941 & 0.0478
& 0.1114 & 0.0916 & 0.1509 & 0.1041 \\

SIDReasoner
& 0.1074 & 0.0890 & 0.1465 & 0.1016
& 0.0568 & 0.0371 & 0.0917 & 0.0482
& 0.1320 & 0.1082 & 0.1627 & 0.1188 \\

OneRec-Think$^\dagger$
& 0.0464 & 0.0398 & 0.0520 & 0.0416
& 0.0413 & 0.0296 & 0.0575 & 0.0349
& 0.1353 & 0.1107 & 0.1506 & 0.1166 \\

SAPO$^\dagger$
& 0.1176 & 0.0931 & 0.1416 & 0.1012
& 0.0620 & 0.0413 & 0.0986 & 0.0529
& 0.1362 & 0.1141 & 0.1643 & 0.1245 \\

\midrule
\rowcolor{AcademicGray}
\multicolumn{13}{c}{\normalsize\textbf{Thinking-Mode Ablation}} \\
\midrule

Stage~1 w/ TK
& 0.1006 & 0.0801 & 0.1319 & 0.0902
& 0.0464 & 0.0305 & 0.0775 & 0.0405
& 0.1130 & 0.0929 & 0.1379 & 0.1010 \\

Stage~2 w/ TK
& 0.1021 & 0.0810 & 0.1291 & 0.0896
& 0.0562 & 0.0361 & 0.0847 & 0.0453
& 0.1286 & 0.1049 & 0.1521 & 0.1125 \\

\rowcolor{gray!15}
Stage~3 w/ TK (Ours)
& 0.1125 & 0.0899 & \underline{0.1524} & 0.1026
& 0.0741 & 0.0458 & \textbf{0.1097} & 0.0572
& 0.1377 & 0.1153 & \textbf{0.1685} & \underline{0.1257} \\

\midrule
Stage~1 w/o TK
& 0.1169 & 0.0947 & 0.1454 & 0.1039
& 0.0612 & 0.0420 & 0.0908 & 0.0516
& 0.1365 & 0.1113 & 0.1624 & 0.1196 \\

Stage~2 w/o TK
& \underline{0.1227}
& \underline{0.1001}
& \textbf{0.1531}
& \underline{0.1100}
& \underline{0.0747}
& \textbf{0.0541}
& 0.1057
& \textbf{0.0641}
& \underline{0.1408}
& \underline{0.1160}
& 0.1642
& 0.1235 \\

\rowcolor{gray!15}
Stage~3 w/o TK (Ours)
& \textbf{0.1246}
& \textbf{0.1020}
& 0.1496
& \textbf{0.1101}
& \textbf{0.0775}
& \underline{0.0507}
& \underline{0.1065}
& \underline{0.0600}
& \textbf{0.1437}
& \textbf{0.1240}
& \underline{0.1663}
& \textbf{0.1306} \\

\bottomrule
\end{tabular}
}
\end{table*}

\section{Analysis of Thinking and Non-thinking Modes}

Based on the performance differences between Thinking and Non-thinking modes presented in Table 3, we further investigate the applicability of the thinking mode in recommendation scenarios. The suitability of Stage 3 Thinking should be evaluated in the context of practical recommender system deployment. Specifically, Stage 3 Thinking is more suitable for multi-stage recommendation systems that can accommodate additional reasoning budgets and prioritize candidate coverage, rather than for all online recommendation scenarios where ultra-low latency and direct ranking are the primary objectives.

First, from the perspective of practical recommendation pipelines, candidate retrieval and final ranking have fundamentally different optimization objectives. In recommender systems consisting of a retrieval stage and a downstream reranking module, the reranker can adjust the ranking positions of retrieved candidates but cannot recover target items that were never included in the candidate set. Therefore, Recall@K is particularly important for the retrieval stage. Table 3 shows that, in Stage 3, Thinking improves Recall@10 over Non-thinking by 0.28, 0.32, and 0.22 percentage points on Industrial, Games, and Office, respectively. In particular, Stage 3 Thinking achieves the highest Recall@10 among all reported configurations on Games and Office.

\textbf{Therefore, for candidate generation tasks equipped with downstream reranking capabilities and sufficient computational budgets for additional reasoning, Stage 3 Thinking provides an operating point that prioritizes retrieval coverage.}

Second, we believe that explicit reasoning has potential value for long-tail item retrieval. The proportions of long-tail items in the three datasets are 35.0\% for Office, 35.7\% for Industrial, and 36.5\% for Games, respectively. We compare the Thinking and Non-thinking modes in Stage 3 on the long-tail subsets of these datasets. The results are presented in Table 4.

\begin{table}[htbp]
\centering
\caption{Performance Comparison between Thinking and Non-thinking on Long-tail Items}
\small
\begin{tabularx}{\linewidth}{
    @{}
    l
    r
    >{\centering\arraybackslash}X
    >{\centering\arraybackslash}X
    @{}
}
\toprule
Dataset & Long-tail Number & R@10 (TK vs. w/o TK) & N@10 (TK vs. w/o TK) \\
\midrule
Office     & 1,703 & 5.17 vs. 4.87 (+0.29) & 3.37 vs. 3.44 (-0.07) \\
Industrial & 1,619 & 3.03 vs. 2.59 (+0.43) & 1.36 vs. 1.30 (+0.07) \\
Games      & 2,240 & 6.96 vs. 6.38 (+0.58) & 3.18 vs. 3.09 (+0.09) \\
\bottomrule
\end{tabularx}
\end{table}

By analyzing the model performance under the two modes, we observe that for popular items with sufficient user interactions, models can typically learn strong predictive signals from existing behavioral patterns. Consequently, direct SID decoding may already achieve satisfactory ranking performance. \textbf{However, for long-tail items with relatively few interactions, collaborative signals are inherently sparse, and explicit reasoning provides an alternative modeling pathway.} Specifically, by analyzing the latent semantic associations in users' historical interactions, explicit reasoning can help discover candidate items that have relatively low interaction frequencies but are nevertheless relevant to user preferences. This observation further motivates our investigation into improving explicit-reasoning-based recommendation.

Finally, we measure the average inference latency per sample under the two modes. We deploy our model on four NVIDIA A100 80GB GPUs and evaluate it using both Thinking and Non-thinking modes. \textbf{Thinking requires an average of 2.09 seconds per sample across the three test datasets, whereas Non-thinking requires only 0.33 seconds per sample.}

Given that the above supplementary experiments demonstrate the substantial improvements brought by Thinking in long-tail item retrieval, \textbf{we propose a simple adaptive strategy that determines whether to activate Thinking based on whether a user's interaction history is characterized by relatively sparse interactions with long-tail items.} With this selective activation strategy, the average inference latency is reduced to 0.87 seconds per sample. The detailed recommendation performance is presented below. \textbf{Compared with always activating Thinking, the mixed strategy improves most reported evaluation metrics while reducing inference latency by more than half.}

\begin{table}[htbp]
\centering
\caption{Recommendation Performance under the Adaptive Thinking Strategy}
\small
\begin{tabularx}{\linewidth}{
    @{}
    l
    l
    *{4}{>{\centering\arraybackslash}X}
    @{}
}
\toprule
Dataset & Method (Stage 3) & R@5 & N@5 & R@10 & N@10 \\
\midrule
Office & DG-HCA (w/ TK)  & 13.77 & 11.53 & 16.85 & 12.57 \\
Office & DG-HCA (w/o TK) & 14.37 & 12.40 & 16.63 & 13.06 \\
Office & Mix             & 14.24 & 11.90 & 16.73 & 12.70 \\
\midrule
Industrial & DG-HCA (w/ TK)  & 11.25 & 8.99  & 15.24 & 10.26 \\
Industrial & DG-HCA (w/o TK) & 12.46 & 10.20 & 14.96 & 11.01 \\
Industrial & Mix             & 12.29 & 10.12 & 15.11 & 11.03 \\
\midrule
Games & DG-HCA (w/ TK)  & 7.41 & 4.58 & 10.97 & 5.72 \\
Games & DG-HCA (w/o TK) & 7.75 & 5.07 & 10.65 & 6.00 \\
Games & Mix             & 7.95 & 5.09 & 10.86 & 6.03 \\
\bottomrule
\end{tabularx}
\end{table}

In summary, we argue that the practical value of Stage 3 Thinking lies in providing recommender systems with additional semantic reasoning and candidate discovery capabilities, rather than serving as the default reasoning mode for every recommendation request. DG-HCA further enhances the effectiveness of converting explicit reasoning into actual recommendation outcomes through retrieval-feedback-driven dual-granularity credit assignment.

\section{Implementation Details for Training}

We summarize the training-related hyperparameters in Table~\ref{tab:stage3_training_configuration}  and Table~\ref{tab:hyperparameters}.
For \textbf{Stage 1} and \textbf{Stage 2}, we follow the training configurations
and procedures of SIDReasoner~\citep{he2026reasoning}. Specifically, in Stage 1, the
RQ-VAE Tokenization directly uses the precomputed SID indices generated
by the SIDReasoner preprocessing protocol, without retraining the RQ-VAE
tokenizer. In actual experiments, the SFT procedure in Stage 1 consists of two consecutive
sub-stages, namely SID--Language Alignment and
Reasoning Activation. 

\begin{table*}[htbp]
\centering
\caption{Stage~3 training configuration used for DG-HCA.}
\label{tab:stage3_training_configuration}
\renewcommand{\arraystretch}{1.02}
\resizebox{0.90\textwidth}{!}{%
\begin{tabular}{@{}lll@{}}
\toprule
Category & Parameter & Value \\
\midrule
Data & Initialization & Merged Stage~2 GRPO checkpoint \\
Data & Training / monitoring data & Full training split / fixed validation subset \\
Data & Prompt collection batch per GPU & 8 \\
Data & Consecutive rollout chunks per macro-batch & 8 \\
Data & Global rollout prompt batch & $8\times8\times4=256$ \\
Data & Sampled trajectories per prompt $G$ & 6 \\
Data & Trajectories per rollout macro-batch & $256\times6=1{,}536$ \\
Data & PPO prompt minibatch & 128 global / 32 per GPU \\
Data & PPO rollout microbatch per GPU & 8 trajectories \\
Data & Microbatches per full optimizer step & $(32\times6)/8=24$ per GPU \\
Data & Maximum prompt length & 1,024 tokens \\
Data & Maximum reasoning-response length & 512 tokens \\
\midrule
Algorithm & Training objective & DG-HCA \\
Algorithm & CoT advantage estimator & Group-normalized ranking-driven reward \\
Algorithm & Group-normalization threshold $\epsilon_R$ & $10^{-6}$; constant groups receive zero advantage \\
Algorithm & Invalid-trajectory reward $R_{\mathrm{inv}}$ & $-0.2$ \\
Algorithm & Constrained-Beam width $B$ & 10 \\
Algorithm & Target-Path Recovery & Enabled \\
Algorithm & SID depth weights $(\lambda_1,\lambda_2,\lambda_3)$ & $(0.2,0.3,0.5)$ \\
Algorithm & Prefix-support saturation $\kappa$ & 2.0 \\
Algorithm & Smooth evidence range $(w_{\min},w_{\max})$ & $(0.2,1.0)$ \\
Algorithm & Maximum target credit $A_{\max}$ & 2.0 \\
Algorithm & SID-branch coefficient $\eta$ & 0.02 \\
\midrule
Optimization & Trainable parameters & LoRA adapter \\
Optimization & Optimizer & AdamW \\
Optimization & Learning rate & $5\times10^{-7}$ (constant; no scheduler) \\
Optimization & AdamW $(\beta_1,\beta_2)$ / epsilon & $(0.9,0.999)$ / $10^{-8}$ \\
Optimization & Weight decay & 0.01 \\
Optimization & PPO epochs per rollout macro-batch & 1 \\
Optimization & PPO minibatch shuffling & False \\
Optimization & Ratio clip $\epsilon$  & 0.2  \\
Optimization & KL estimator / coefficient $\beta_{\mathrm{KL}}$ & Low-variance KL / 0.001 \\
Optimization & Entropy regularization coefficient & 0 \\
Optimization & Maximum gradient norm & 1.0 \\
Optimization & LoRA rank / alpha / dropout & 16 / 32 / 0 \\
Optimization & LoRA bias & None \\
Optimization & LoRA target projections & \texttt{q\_proj}, \texttt{k\_proj}, \texttt{v\_proj}, \texttt{o\_proj}, \texttt{gate\_proj}, \texttt{up\_proj}, \texttt{down\_proj} \\
\midrule
Rollout/Search & Generation backend & Hugging Face Transformers \texttt{model.generate} \\
Rollout/Search & Rollout mode & Online and synchronous \\
Rollout/Search & Reasoning generation & Sampling; stop after \texttt{</think>} \\
Rollout/Search & Temperature / top-$p$ & 1.0 / 1.0 \\
Rollout/Search & SID retrieval & Deterministic catalog-constrained Beam Search \\
Rollout/Search & Beam count / returned candidates & 10 / 10 \\
Rollout/Search & Beam scoring batch size & 100 \\
Rollout/Search & Maximum Beam conditioning length & 1,536 tokens \\
Rollout/Search & Maximum SID decoding length & 32 tokens \\
Rollout/Search & Maximum sequences per log-probability forward pass & 8 \\
Rollout/Search & Beam post-processing & Remove malformed, out-of-catalog, and duplicate SIDs \\
Rollout/Search & Reference policy & Stage~2 base policy with the LoRA adapter disabled \\
\midrule
Parallelism/Memory & Distributed strategy / number of GPUs & DDP / 4 \\
Parallelism/Memory & Numerical precision & bfloat16 \\
Parallelism/Memory & Gradient checkpointing & Enabled, non-reentrant \\
Parallelism/Memory & DDP unused-parameter detection / buffer broadcast & True / False \\
Parallelism/Memory & KV cache during training / generation & Disabled / enabled \\
\midrule
Trainer & Total epochs & 2 \\
Trainer & Training and sampling seed & 42 \\
Trainer & Training-data shuffling & Enabled with a distributed sampler \\
Trainer & Checkpoint frequency & Every 0.1 epoch \\
Trainer & batch size / seed &  4 / 20260705 \\
Trainer & Metric logging frequency & Every optimizer step \\
Trainer & Saved checkpoint content & LoRA adapter and tokenizer \\
\bottomrule
\end{tabular}%
}
\end{table*}


\begin{table}[t]
\centering
\caption{Hyperparameter settings used in the three-stage training pipeline.}
\label{tab:hyperparameters}
\small
\setlength{\tabcolsep}{6pt}
\begin{tabular}{@{}lll@{}}
\toprule
Stage & Hyperparameter & Value \\
\midrule
Shared
& SID depth $D$ & $3$ \\

\midrule
Stage 1
& Codebook size $M$ & $256$ \\
& Commitment weight $\beta_{\mathrm{com}}$ & -- \\
& Embedding dimension $d_{\mathrm{emb}}$ & -- \\

\midrule
Stage 2
& Rollouts per history $G$ & $16$ \\
& Advantage stabilizer $\varepsilon$ & $10^{-6}$ \\
& PPO clipping threshold $\epsilon_G$ & $0.2$ \\
& KL coefficient $\beta_G$ & $0.001$ \\

\midrule
Stage 3
& Trajectories per history $G$ & $6$ \\
& Beam width $B$ & $10$ \\
& Invalid-trajectory reward $R_{\mathrm{inv}}$ & $-0.2$ \\
& Advantage stabilizer $\varepsilon_R$ & $10^{-6}$ \\
& Prefix-support saturation $\kappa$ & $2.0$ \\
& Minimum credit weight $w_{\min}$ & $0.2$ \\
& Maximum credit weight $w_{\max}$ & $1.0$ \\
& Credit scale $A_{\max}$ & $2.0$ \\
& Hierarchy weights $(\lambda_1,\lambda_2,\lambda_3)$
    & $(0.2,\,0.3,\,0.5)$ \\
& SID-branch weight $\eta$ & $0.02$ \\
& PPO clipping threshold $\epsilon$ & $0.2$ \\
& KL coefficient $\beta_{\mathrm{KL}}$ & $0.001$ \\
\bottomrule
\end{tabular}
\end{table}

\section{GRPO for Reasoning-Mode Guidance}
\label{sec:GRPO_guidance}
The reward and advantage notation in this appendix is specific to Stage~2.
Given a user history $\mathcal H$, the model first generates a reasoning trajectory $\tau_g$ and then predicts an SID $y_g$.
Let $m_g$ denote the length of the longest correct prefix shared by $y_g$ and the target SID $y^*$, $\mathcal Y_{\mathrm{catalog}}$ the set of valid SIDs corresponding to catalog items, and $\lambda_{\mathrm{val}}\ge 0$ the validity-reward weight.
Stage~2 uses the outcome-level reward 
$R_g
=
2^{m_g-D}
+
\lambda_{val} \cdot
\mathbf 1[y_g\in\mathcal Y_{\mathrm{catalog}}]$, where the first term is a hierarchical prefix reward and the second encourages valid SID generation.
The group-normalized advantage is
$\hat A_g
=
\frac{R_g-\mu}{\sigma+\varepsilon}$, where $\mu$ and $\sigma$ are the group-wise reward mean and standard deviation, respectively, and $\varepsilon>0$ ensures numerical stability.

For the complete rollout $o_g=\tau_g\circ y_g$, the token-level importance ratio is
$\rho_{g,t}
=
\frac{
\pi_\theta(o_{g,t}\mid\mathcal H,o_{g,<t})
}{
\pi_{\theta_{\mathrm{old}}}(o_{g,t}\mid\mathcal H,o_{g,<t})
}
$. GRPO adopts the standard clipped surrogate objective:
\begin{equation}
\begin{aligned}
\mathcal L_{\mathrm{GRPO}}
=&-\mathbb E_{g,t}\!\left[
\min\!\left(
\rho_{g,t}\hat A_g,\,
\operatorname{clip}
(\rho_{g,t},1-\epsilon_{\mathrm G},1+\epsilon_{\mathrm G})
\hat A_g
\right)
\right] \\
&+\beta_{\mathrm G}
D_{\mathrm{KL}}(\pi_\theta\|\pi_{\mathrm{ref}}),
\end{aligned}
\end{equation}
where $\epsilon_{\mathrm G}$ is the clipping threshold and $\beta_{\mathrm G}$ controls the KL regularization strength.
A key limitation is that all tokens within the same rollout share the same sequence-level advantage, i.e., $\hat A_{g,t}=\hat A_g$.
Stage~2 uses this coarse-grained signal for reasoning-mode guidance, while DG-HCA in Stage~3 further decomposes credit assignment across two granularities: the reasoning trajectory and hierarchical SID decisions.

It is worth noting that SIDReasoner uses GRPO as its main training method and trains for 10 epochs, whereas our method only uses GRPO as a guide for the thinking mode and trains with GRPO for 2 epochs. Our more important innovation is Stage 3 (DG-HCA).

\section{More Analysis}
\subsection{General Capability Evaluation}

We further evaluate the models obtained after each of the three training stages on general-purpose benchmarks. MMLU~\citep{hendrycks2020measuring} evaluates multidisciplinary knowledge understanding and reasoning, IFEval~\citep{zhou2023instruction} measures instruction-following ability under complex instructions and formatting constraints, GSM8K~\citep{cobbe2021training} assesses multi-step reasoning on grade-school mathematical problems, and LogiQA~\citep{liu2020logiqa} focuses on conditional analysis, deductive reasoning, and logical inference.

\begin{table*}[htbp]
\centering
\caption{General capability evaluation across different training stages and recommendation datasets.}
\label{tab:general_capability}
\resizebox{\textwidth}{!}{
\begin{tabular}{ccccccccccccc}
\toprule
\rowcolor{AcademicBlue}
\multirow{2}{*}{Stage}
& \multicolumn{3}{c}{\textbf{MMLU}}
& \multicolumn{3}{c}{\textbf{IFEval}}
& \multicolumn{3}{c}{\textbf{GSM8K}}
& \multicolumn{3}{c}{\textbf{LogiQA}} \\
\cmidrule(lr){2-4}
\cmidrule(lr){5-7}
\cmidrule(lr){8-10}
\cmidrule(lr){11-13}

& Industrial & Office & Games
& Industrial & Office & Games
& Industrial & Office & Games
& Industrial & Office & Games \\
\midrule

\rowcolor{AcademicGray}
\textit{Qwen3-1.7B}
& \multicolumn{3}{c}{0.2295}
& \multicolumn{3}{c}{0.2292}
& \multicolumn{3}{c}{0.4958}
& \multicolumn{3}{c}{0.3241} \\

\midrule

Stage~1
& \textbf{0.5310} & \textbf{0.5351} & \underline{0.5126}
& 0.2144 & \textbf{0.2736} & \textbf{0.2403}
& \underline{0.5459} & 0.5019 & 0.3563
& \textbf{0.3103} & \underline{0.3041} & \underline{0.2980} \\

Stage~2
& \underline{0.5291} & \underline{0.5345} & \textbf{0.5128}
& \underline{0.2163} & \textbf{0.2736} & 0.1423
& \textbf{0.5550} & \underline{0.5087} & \textbf{0.5239}
& \textbf{0.3103} & \textbf{0.3088} & 0.2965 \\

Stage~3
& 0.5198 & 0.5031 & 0.5077
& \textbf{0.2236} & \underline{0.2311} & \underline{0.1738}
& \underline{0.5459} & \textbf{0.5466} & \underline{0.5034}
& \underline{0.2903} & 0.2995 & \textbf{0.3164} \\

\bottomrule
\end{tabular}
}
\end{table*}

The results in Table~\ref{tab:general_capability} indicate that the three-stage training pipeline largely preserves the model's general capabilities, with no evident performance collapse across these benchmarks. Interestingly, we observe an improvement on MMLU, which may be attributed to the inclusion of general reasoning-oriented data in the Stage~1 fine-tuning corpus. This suggests that incorporating such data during the alignment stage can help mitigate the degradation of general capabilities while adapting the model to recommendation-specific objectives.

\subsection{Training Dynamics}
On the Industrial dataset, we further continue training the Stage~2 checkpoint with GRPO for two additional epochs and compare it against Stage~3 trained with DG-HCA. We track the response length and generation entropy throughout training, as illustrated in the figure. Compared with continued GRPO training, DG-HCA exhibits no evident downward trend in either response length or entropy, and neither quantity collapses during optimization. These training dynamics suggest that DG-HCA can smoothly continue fine-grained optimization after GRPO has established a reasonable reasoning mode, while preserving response diversity and generation behavior and further improving recommendation performance.
\begin{figure}[htbp]
    \centering
    \includegraphics[width=\linewidth]{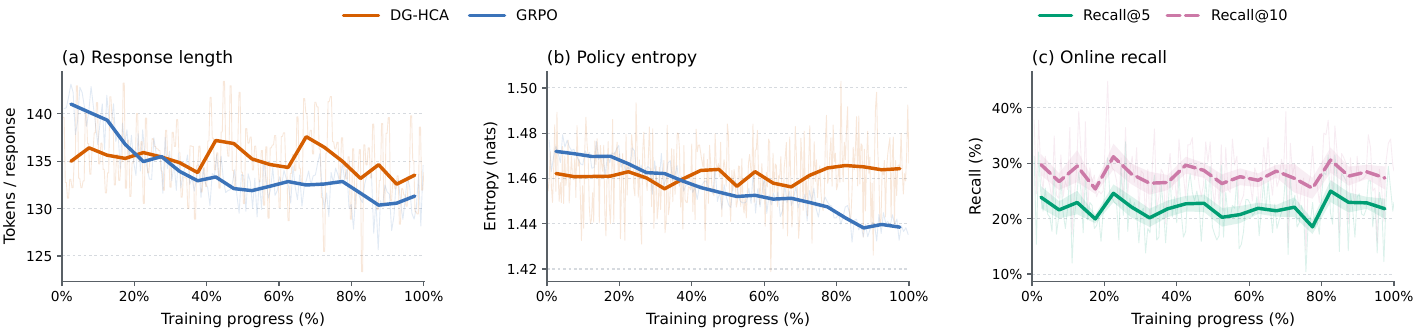}
    \caption{\textbf{(a)} Changes in response length during training with DG-HCA and GRPO. \textbf{(b)} Changes in policy entropy during training with DG-HCA and GRPO. \textbf{(c)} Recall@$K$ curves obtained after Beam Search during DG-HCA training.}
\end{figure}



\subsection{More Ablation Studies}

In this subsection, we conduct additional ablation studies on DG-HCA to better understand how its hyperparameter settings and individual components contribute to model performance. For computational efficiency, we restrict these experiments to the Industrial and Scientific dataset.

We first investigate the effect of the number of beam candidates while keeping all other hyperparameters fixed during training. The results are summarized in Table~\ref{tab:beam_candidates}. By default, DG-HCA uses $10$ beam candidates. Reducing this number to $5$ leads to substantial performance degradation in Recall@$5$ and NDCG@$5$. Increasing the number beyond the default yields modest improvements in NDCG@$5$ and NDCG@$10$, but provides limited gains on the remaining metrics, while incurring higher computational costs and substantially longer training times. These results suggest that using $10$ beam candidates offers a favorable trade-off between model performance and computational efficiency.

\begin{table}[htbp]
    \centering
    \caption{Effect of the number of Beam Candidates on DG-HCA performance on the Industrial and Scientific dataset. The row shaded in gray reports the results obtained using the default configuration.}
    \label{tab:beam_candidates}
    \begin{tabular}{c|cccc}
        \toprule
        Training Beam Candidates & $\mathrm{R}@5$ & $\mathrm{N}@5$ & $\mathrm{R}@10$ & $\mathrm{N}@10$ \\
        \midrule
        5  & 0.1059          & 0.0855          & 0.1500          & 0.0995           \\
        \rowcolor{gray}
        10 & \textbf{0.1125} & 0.0899          & \textbf{0.1524} & 0.1026          \\
        20 & 0.1116          & \textbf{0.0907} & 0.1507          & \textbf{0.1032} \\
        \bottomrule
    \end{tabular}
\end{table}

We further investigate the relative contributions of the CoT Branch Loss and the SID Branch Loss by conducting ablation studies on the weighting coefficient $\eta$ and the inclusion of the CoT Branch Loss. Specifically, when the CoT Branch Loss is disabled, we still follow the same inference procedure of first generating the reasoning trajectory and subsequently performing Beam Search; however, gradients from the CoT Branch Loss are no longer backpropagated during training. The detailed results are reported in Table~\ref{tab:loss_ablation}.

As shown in the table, removing the CoT Branch Loss leads to consistent performance degradation across all four evaluation metrics. This observation indicates that relying solely on the SID-level credit signal is insufficient to fully substitute for the direct optimization of the reasoning process. Therefore, we conclude that the CoT Branch Loss provides an independent and consistently positive contribution to the overall performance of DG-HCA. Furthermore, increasing the value of $\eta$ does not yield consistent performance gains. These results suggest that the SID-level supervision should serve as a weak auxiliary signal rather than dominate the joint optimization objective.

\begin{table}[htbp]
    \centering
    \caption{Ablation study of CoT Loss and the SID Loss weight
    $\eta$ on the Industrial and Scientific
    dataset. The row shaded in gray reports the results obtained using the default configuration.}
    \label{tab:loss_ablation}
    \begin{tabular}{c|c|cccc}
        \toprule
        CoT Loss & $\eta$
        & $\mathrm{R}@5$ & $\mathrm{N}@5$
        & $\mathrm{R}@10$ & $\mathrm{N}@10$ \\
        \midrule
        \rowcolor{gray}
        \ding{51} & 0.02
        & \textbf{0.1125} & \textbf{0.0899}
        & 0.1524 & \textbf{0.1026} \\

        \ding{51} & 0.10
        & 0.1094 & 0.0888
        & 0.1522 & 0.1025 \\

        \ding{51} & 0.50
        & 0.1101 & 0.0889
        & \textbf{0.1529} & 0.1026 \\

        \ding{51} & 1.00
        & 0.1105 & 0.0883
        & 0.1522 & 0.1015 \\
        \midrule
        \ding{55} & 0.02
        & 0.1099 & 0.0888
        & 0.1513 & 0.1021 \\
        \bottomrule
    \end{tabular}
\end{table}

\section{Theoretical Analysis}
\label{app:theory}

This appendix provides a theoretical analysis of DG-HCA from four
perspectives. We first show that the ranking-driven reasoning reward is a
bounded refinement of the per-instance single-target $\mathrm{NDCG}@B$
objective. We then study the informativeness of hierarchical SID credit
when trajectory-level group-relative advantages vanish. Next, we analyze
the clipped SID surrogate through its coordinate-wise sign behavior and
local contrastive structure. Finally, we examine the length-normalized
policy ratio used for multi-token recovery actions.

\paragraph{Boundary conventions.}
We assume $B\ge1$. If a valid reasoning trajectory produces an empty
constrained Beam, its valid-miss reward in Eq.~\ref{eq:rg} is set to $0$
and no SID action group is constructed. Invalid trajectories and
trajectories without an exact target hit are assigned retrieval score $0$.

\subsection{Reward-Level Bounded Refinement of the Retrieval Objective}
\label{app:theory-ranking}

Let $\omega(r)=1/\log_2(r+1)$ denote the rank discount. For a non-exact
candidate $\tilde y$, define its longest target-prefix length as
\begin{equation}
m(\tilde y,y^*)
=
\max\left\{
h\in\{0,\ldots,D\}:
\tilde y_{1:h}=y^*_{1:h}
\right\},
\end{equation}
and its hierarchical prefix score as
\begin{equation}
\psi(\tilde y,y^*)
=
\mathbf{1}\!\left[m(\tilde y,y^*)>0\right]
2^{m(\tilde y,y^*)-D}.
\end{equation}

For a reasoning trajectory and its constrained Beam of width at most $B$,
define the single-target retrieval score by
\begin{equation}
N_B
=
\begin{cases}
\omega(r), &
\text{if the trajectory is valid and }y^*
\text{ appears at rank }r\le B,\\
0, & \text{otherwise}.
\end{cases}
\end{equation}
With a single relevant target item, $N_B$ is exactly the per-instance
$\mathrm{NDCG}@B$.

Let $\mathsf H$ denote the event of a valid exact Top-$B$ hit,
$\mathsf M$ the event of a valid miss, and $\mathsf I$ the event of an
invalid reasoning trajectory. These events form a partition of the
trajectory space. Let $\delta_B=\omega(B)/2$ and
$\alpha=-R_{\mathrm{inv}}>0$.

\begin{theorem}[Reward-level bounded retrieval refinement]
\label{thm:bounded-refinement}
For every policy $\pi$, define
$J_R(\pi)=\mathbb E_\pi[R_B]$,
$J_N(\pi)=\mathbb E_\pi[N_B]$, and
$p_{\mathrm{inv}}(\pi)=\Pr_\pi(\mathsf I)$. Then
\begin{equation}
J_R(\pi)
=
J_N(\pi)
+
S(\pi)
-
\alpha p_{\mathrm{inv}}(\pi),
\end{equation}
where $S(\pi)=\mathbb E_\pi[R_B\mathbf{1}_{\mathsf M}]$ and
$0\le S(\pi)\le\delta_B\Pr_\pi(\mathsf M)$. Consequently,
\begin{equation}
J_N(\pi)-\alpha p_{\mathrm{inv}}(\pi)
\le
J_R(\pi)
\le
\delta_B+(1-\delta_B)J_N(\pi).
\end{equation}

For any tolerance $\xi\in[0,1]$, define
$\Pi_\xi=\{\pi\in\Pi:p_{\mathrm{inv}}(\pi)\le\xi\}$.
Assume $\Pi_\xi$ is non-empty and the relevant maximizers exist. Let
$J_N^*=\max_{\pi\in\Pi_\xi}J_N(\pi)$ and
$\pi_R\in\arg\max_{\pi\in\Pi_\xi}J_R(\pi)$. Then
\begin{equation}
J_N(\pi_R)
\ge
\frac{J_N^*-\delta_B-\alpha\xi}{1-\delta_B},
\end{equation}
or equivalently,
\begin{equation}
J_N^*-J_N(\pi_R)
\le
\frac{\delta_B(1-J_N^*)+\alpha\xi}{1-\delta_B}.
\end{equation}
\end{theorem}

\begin{proof}
On $\mathsf H$, Eq.~\ref{eq:rg} gives
$R_B=\omega(r)=N_B$. On $\mathsf I$, we have
$R_B=R_{\mathrm{inv}}=-\alpha$ and $N_B=0$.

On $\mathsf M$, an empty constrained Beam gives $R_B=0$ by convention.
Otherwise every Beam candidate is non-exact, so
$m(\tilde y,y^*)\le D-1$ and therefore
$\psi(\tilde y,y^*)\le1/2$. Since $\omega(j)\le1$,
\begin{equation}
0
\le
R_B
=
\omega(B)
\max_j
\left[
\psi(\tilde y_j,y^*)\omega(j)
\right]
\le
\frac{\omega(B)}{2}
=
\delta_B.
\end{equation}
Taking expectations over
$\mathsf H\dot\cup\mathsf M\dot\cup\mathsf I$ yields
\begin{equation}
J_R(\pi)
=
J_N(\pi)
+
S(\pi)
-
\alpha p_{\mathrm{inv}}(\pi),
\end{equation}
with $0\le S(\pi)\le\delta_B\Pr_\pi(\mathsf M)$.

Because $S(\pi)\ge0$, the decomposition gives
$J_R(\pi)\ge J_N(\pi)-\alpha p_{\mathrm{inv}}(\pi)$. For the upper bound,
$N_B\le\mathbf{1}_{\mathsf H}$ implies
$J_N(\pi)\le\Pr_\pi(\mathsf H)$. Since
$\Pr_\pi(\mathsf M)\le1-\Pr_\pi(\mathsf H)$,
\begin{equation}
\begin{aligned}
J_R(\pi)
&\le
J_N(\pi)+\delta_B\Pr_\pi(\mathsf M)\\
&\le
J_N(\pi)+\delta_B\bigl(1-J_N(\pi)\bigr)\\
&=
\delta_B+(1-\delta_B)J_N(\pi).
\end{aligned}
\end{equation}

Let $\pi_N\in\arg\max_{\pi\in\Pi_\xi}J_N(\pi)$. Since
$\pi_N\in\Pi_\xi$, $p_{\mathrm{inv}}(\pi_N)\le\xi$. Applying the lower
bound to $\pi_N$ gives
\begin{equation}
\begin{aligned}
J_R(\pi_N)
&\ge
J_N(\pi_N)-\alpha p_{\mathrm{inv}}(\pi_N)\\
&\ge
J_N^*-\alpha\xi.
\end{aligned}
\end{equation}
By the optimality of $\pi_R$ over the same restricted class,
\begin{equation}
J_R(\pi_R)
\ge
J_R(\pi_N)
\ge
J_N^*-\alpha\xi.
\end{equation}
Combining this with
$J_R(\pi_R)\le\delta_B+(1-\delta_B)J_N(\pi_R)$ yields
\begin{equation}
J_N^*-\alpha\xi
\le
\delta_B+(1-\delta_B)J_N(\pi_R),
\end{equation}
which gives the stated bound after rearrangement.
\end{proof}

\begin{corollary}[Exact reward-level optimizer coincidence under rank-one realizability]
\label{cor:exact-consistency}
Suppose there exists a policy $\pi^*\in\Pi$ for which the target SID appears
at Beam rank one almost surely. Then
\begin{equation}
\arg\max_{\pi\in\Pi}J_R(\pi)
=
\arg\max_{\pi\in\Pi}J_N(\pi).
\end{equation}
\end{corollary}

\begin{proof}
Both raw objectives are bounded above by one. The equality $J_N(\pi)=1$
holds if and only if the target appears at rank one almost surely. The same
condition is necessary and sufficient for $J_R(\pi)=1$: a rank-one hit
receives reward $1$, every lower-ranked hit receives $\omega(r)<1$, every
valid miss receives at most $\delta_B<1$, and every invalid trajectory
receives a negative reward. Since rank one is realizable, the common upper
bound is attainable and the maximizing policy sets coincide.
\end{proof}

\begin{corollary}[Within-group order preservation under group normalization]
\label{cor:group-order}
For two reasoning trajectories $g$ and $h$ sampled for the same user
history,
\begin{equation}
A_g-A_h
=
\frac{R_g-R_h}{\sigma_R+\varepsilon_R}.
\end{equation}
Since $\sigma_R+\varepsilon_R>0$, $R_g>R_h$ if and only if $A_g>A_h$.
\end{corollary}

\begin{remark}[Scope of the reward-level result]
\label{rem:reward-scope}
The tolerance $\xi$ controls the admissible invalid-trajectory probability
in the analysis, while $\alpha=-R_{\mathrm{inv}}$ is the magnitude of the
invalidity penalty. The bound follows from the one-sided relation
$J_R(\pi)\ge J_N(\pi)-\alpha p_{\mathrm{inv}}(\pi)$.
The result concerns the raw ranking-driven reward in Eq.~\ref{eq:rg};
the complete DG-HCA objective additionally contains group normalization,
clipping, the SID branch, and KL regularization.
\end{remark}

\subsection{Hierarchical Informativeness under Sparse Group Feedback}
\label{app:theory-informativeness}

For an admissible rollout group
$\mathcal G=\{(\tau_g,\mathcal B_g)\}_{g=1}^{G}$, define
\begin{equation}
\mathfrak I_{\mathrm{CoT}}
=
\left\{
\mathcal G:
\exists g,\ A_g\neq0
\right\},
\end{equation}
and
\begin{equation}
\mathfrak I_{\mathrm{DG}}
=
\left\{
\mathcal G:
\exists g,\ A_g\neq0
\ \text{or}\
\exists(g,d,a),\ \Gamma_{g,d}(a)\neq0
\right\}.
\end{equation}

We first establish a structural property of the recovery group at the
frontier where Beam Search departs from the target path.

\begin{lemma}[Non-degeneracy of the recovery group]
\label{lem:recovery-completeness}
Suppose the constrained Beam is non-empty and misses the target, i.e.,
$\mathcal B_g\neq\varnothing$ and $y^*\notin\mathcal B_g$. Then
$p_g<D$. Moreover, at the recovery depth $d=p_g+1$,
\begin{equation}
|\mathcal A_{g,d}|\ge2.
\end{equation}
\end{lemma}

\begin{proof}
Because $y^*\notin\mathcal B_g$, no Beam candidate matches the target SID
at all $D$ levels, so $p_g<D$. Let $d=p_g+1$.

Since $\mathcal B_g$ is non-empty, the definition of $p_g$ guarantees that
there exists at least one candidate $\tilde y_{g,j}\in\mathcal B_g$ such
that $\tilde y_{g,j,1:p_g}=y^*_{1:p_g}$. Hence its suffix
$\tilde y_{g,j,d:D}$ belongs to the Beam-derived competitor set in the
recovery group.

Target-Path Recovery explicitly inserts the target suffix $y^*_{d:D}$ into
the same group. Moreover,
$\tilde y_{g,j,d:D}\neq y^*_{d:D}$; otherwise the prefix equality together
with suffix equality would imply $\tilde y_{g,j}=y^*$, contradicting
$y^*\notin\mathcal B_g$. Thus $\mathcal A_{g,d}$ contains the target
recovery suffix and at least one distinct Beam-derived suffix, which proves
$|\mathcal A_{g,d}|\ge2$.
\end{proof}

\begin{theorem}[Hierarchical informativeness expansion]
\label{thm:informativeness}
For every admissible rollout-group space,
\begin{equation}
\mathfrak I_{\mathrm{CoT}}
\subseteq
\mathfrak I_{\mathrm{DG}}.
\end{equation}

Assume $A_{\max}>0$, $0\le w_{\min}\le w_{\max}$,
$w_{\max}>0$, and $\kappa>0$. If the admissible rollout space contains at
least one group $\mathcal G^\dagger$ with equal trajectory rewards
$R_1=\cdots=R_G$ and at least one valid non-empty Beam miss satisfying
$0<p_g<D$, then
\begin{equation}
\mathfrak I_{\mathrm{CoT}}
\subsetneq
\mathfrak I_{\mathrm{DG}}.
\end{equation}
\end{theorem}

\begin{proof}
The non-strict inclusion follows directly from the definition of
$\mathfrak I_{\mathrm{DG}}$, because DG-HCA retains the trajectory-level
CoT branch.

For strictness, consider a witness group $\mathcal G^\dagger$ satisfying
$R_1=\cdots=R_G$. Then $\mu_R=R_g$ for all $g$, and
\begin{equation}
A_g
=
\frac{R_g-\mu_R}{\sigma_R+\varepsilon_R}
=
0,
\qquad
g=1,\ldots,G.
\end{equation}
Hence $\mathcal G^\dagger\notin\mathfrak I_{\mathrm{CoT}}$.

Take a valid non-empty Beam miss in $\mathcal G^\dagger$ with
$0<p_g<D$, and let $d=p_g+1$. By
Lemma~\ref{lem:recovery-completeness},
$|\mathcal A_{g,d}|\ge2$. Since $p_g>0$, at least one Beam candidate
supports $y^*_{1:p_g}$. We distinguish the two recovery cases in the
definition of $e_{g,d}$. If $1\le p_g\le D-2$, then $r_{g,p_g}$ is
well-defined and
\[
e_{g,d}=\omega(r_{g,p_g})>0.
\]
If $p_g=D-1$, then $n_{g,D-1}\ge1$; together with $B\ge1$ and
$\kappa>0$, Eq.~\ref{eq:7} gives $q_{g,D-1}>0$, and hence
\[
e_{g,d}=q_{g,D-1}>0.
\]
Therefore, in either case, $e_{g,d}>0$.

The local credit magnitude is
\begin{equation}
\gamma_{g,d}
=
A_{\max}
\left[
w_{\min}
+
(w_{\max}-w_{\min})e_{g,d}
\right].
\end{equation}
If $w_{\min}>0$, the bracket is positive. If $w_{\min}=0$, then
$w_{\max}>0$ and $e_{g,d}>0$ again make it positive. Thus
$\gamma_{g,d}>0$. By Eq.~\ref{eq:8}, the target action receives positive
credit and every competitor receives negative credit. Consequently,
$\mathcal G^\dagger\in\mathfrak I_{\mathrm{DG}}$ while
$\mathcal G^\dagger\notin\mathfrak I_{\mathrm{CoT}}$, proving the
conditional strict inclusion.
\end{proof}

\begin{remark}[Boundary cases]
\label{rem:informativeness-boundaries}
The strictness statement in Theorem~\ref{thm:informativeness} requires the
existence of a witness group with equal trajectory rewards and a valid
partial-prefix Beam miss. Without such a group, only
$\mathfrak I_{\mathrm{CoT}}\subseteq\mathfrak I_{\mathrm{DG}}$ is
guaranteed.

When $p_g=0$, DG-HCA sets $e_{g,1}=0$, so
$\gamma_{g,1}=A_{\max}w_{\min}$. Root-level recovery can therefore provide
non-zero SID credit when $w_{\min}>0$ and the recovery group contains a
competitor. For $1\le p_g\le D-2$, recovery evidence is positive because
$\omega(r_{g,p_g})>0$; for $p_g=D-1$, positivity follows from
$q_{g,D-1}>0$. If all reasoning trajectories are invalid, all
trajectory-level advantages vanish and no valid Beam evidence is available
for SID-level contrast.
\end{remark}

\subsection{Coordinate-Wise Sign Stability of the Clipped SID Surrogate}
\label{app:theory-sign}

Recall
\[
\bar\rho
=
\operatorname{clip}(\rho,1-\epsilon,1+\epsilon),
\]
and
\begin{equation}
\Phi(\rho,A)
=
\min\!\left(
\rho A,
\bar\rho A
\right).
\end{equation}
The following result characterizes the behavior of the surrogate with
respect to the scalar log-ratio coordinate $\log\rho$.

\begin{theorem}[Coordinate-wise sign stability]
\label{thm:global-sign}
Assume $0<\epsilon<1$ and $\rho>0$.

For $A>0$,
\begin{equation}
\Phi(\rho,A)
=
A\min\{\rho,1+\epsilon\},
\end{equation}
and
\begin{equation}
\frac{\partial\Phi(\rho,A)}
{\partial\log\rho}
=
A\rho\,
\mathbf{1}\!\left[\rho<1+\epsilon\right]
\ge0
\end{equation}
almost everywhere.

For $A<0$,
\begin{equation}
\Phi(\rho,A)
=
A\max\{\rho,1-\epsilon\},
\end{equation}
and
\begin{equation}
\frac{\partial\Phi(\rho,A)}
{\partial\log\rho}
=
A\rho\,
\mathbf{1}\!\left[\rho>1-\epsilon\right]
\le0
\end{equation}
almost everywhere.

Thus, the clipped surrogate preserves the update direction implied by the
sign of the assigned credit in the corresponding log-ratio coordinate.
Positive credit yields a non-decreasing surrogate up to the upper clipping
boundary, whereas negative credit yields a non-increasing surrogate above
the lower clipping boundary.
\end{theorem}

\begin{proof}
Let
\[
\ell=1-\epsilon,
\qquad
u=1+\epsilon.
\]

For $A>0$, multiplication by $A$ preserves order. Therefore,
\begin{equation}
\begin{aligned}
\Phi(\rho,A)
&=
\min(\rho A,\bar\rho A)\\
&=
A\min(\rho,\bar\rho)\\
&=
A\min\{\rho,u\}.
\end{aligned}
\end{equation}
Hence $\Phi(\rho,A)$ is non-decreasing in $\rho$, and its derivative with
respect to $\log\rho$ is
\begin{equation}
\frac{\partial\Phi(\rho,A)}
{\partial\log\rho}
=
A\rho\,
\mathbf{1}\!\left[\rho<u\right]
\ge0
\end{equation}
almost everywhere.

For $A<0$, multiplication by $A$ reverses order, yielding
\begin{equation}
\begin{aligned}
\Phi(\rho,A)
&=
\min(\rho A,\bar\rho A)\\
&=
A\max(\rho,\bar\rho)\\
&=
A\max\{\rho,\ell\}.
\end{aligned}
\end{equation}
The function $\max\{\rho,\ell\}$ is non-decreasing in $\rho$. Since
$A<0$, $\Phi(\rho,A)$ is non-increasing, and
\begin{equation}
\frac{\partial\Phi(\rho,A)}
{\partial\log\rho}
=
A\rho\,
\mathbf{1}\!\left[\rho>\ell\right]
\le0
\end{equation}
almost everywhere.

This proves the stated coordinate-wise sign behavior.
\end{proof}

\begin{remark}[Coordinate space versus parameter space]
\label{rem:coordinate-parameter}
Theorem~\ref{thm:global-sign} concerns a single surrogate term as a
function of its own coordinate $\log\rho$. In the neural policy, action
log-probabilities share parameters and the total gradient also includes
other SID actions, CoT tokens, and KL regularization. The result therefore
does not imply monotonic changes in every action probability after a
shared-parameter gradient step.
\end{remark}

\subsection{Local Contrastive Geometry of SID Credit}
\label{app:theory-contrastive}

Consider a valid local action group with
$K=|\mathcal A_{g,d}|\ge2$, target action $a^*=a^*_{g,d}$, and credit
magnitude $\gamma=\gamma_{g,d}>0$. Eq.~\ref{eq:8} gives
$\Gamma(a^*)=\gamma$ and
$\Gamma(a)=-\gamma/(K-1)$ for every $a\neq a^*$.

Define
$s_a=\ell_\theta(a\mid x_{g,d})
-\ell_{\theta_{\mathrm{old}}}(a\mid x_{g,d})$, so that
$\rho(a)=e^{s_a}$. The local SID maximization surrogate is
\begin{equation}
J_{g,d}(s)
=
\sum_{a\in\mathcal A_{g,d}}
\Phi\!\left(
e^{s_a},
\Gamma(a)
\right).
\end{equation}

\begin{proposition}[Local centered contrastive geometry]
\label{prop:local-contrastive}
Treating $s=(s_a)_{a\in\mathcal A_{g,d}}$ as local surrogate coordinates,
in a sufficiently small neighborhood of the old policy $s=0$,
\begin{equation}
J_{g,d}(s)
=
\gamma
\left[
s_{a^*}
-
\frac{1}{K-1}
\sum_{a\neq a^*}s_a
\right]
+
O(\|s\|^2).
\end{equation}
Hence the first-order local surrogate geometry favors the target action
log-ratio relative to the mean competitor log-ratio.
\end{proposition}

\begin{proof}
The raw credit is zero-sum:
\[
\sum_a\Gamma(a)
=
\gamma
+
(K-1)
\left(
-\frac{\gamma}{K-1}
\right)
=
0.
\]

At the old policy, $s_a=0$ and hence $\rho(a)=e^{s_a}=1$. Since
$0<\epsilon<1$, the ratio $\rho=1$ lies in the interior of the clipping
interval $[1-\epsilon,1+\epsilon]$. Therefore, there exists a sufficiently
small neighborhood of $s=0$ in which clipping is inactive for every local
action. In this neighborhood,
\[
\Phi(e^{s_a},\Gamma(a))
=
e^{s_a}\Gamma(a).
\]

Using
\[
e^{s_a}
=
1+s_a+O(s_a^2),
\]
we obtain
\begin{equation}
\begin{aligned}
J_{g,d}(s)
&=
\sum_a
\Gamma(a)
\left[
1+s_a+O(s_a^2)
\right]\\
&=
\sum_a\Gamma(a)s_a
+
O(\|s\|^2)\\
&=
\gamma s_{a^*}
-
\frac{\gamma}{K-1}
\sum_{a\neq a^*}s_a
+
O(\|s\|^2).
\end{aligned}
\end{equation}
\end{proof}

\begin{corollary}[Target-versus-competitor ascent direction in score space]
\label{cor:pairwise-preference}
For any competitor $a\neq a^*$, consider at $s=0$ the score-coordinate
direction $s_{a^*}\mapsto s_{a^*}+\delta$ and
$s_a\mapsto s_a-\delta$. The corresponding directional derivative is
\begin{equation}
\gamma+\frac{\gamma}{K-1}
=
\gamma\frac{K}{K-1}
>0.
\end{equation}
\end{corollary}

\begin{remark}
Corollary~\ref{cor:pairwise-preference} describes the local surrogate
geometry in score coordinates. It does not assert that this direction is
exactly realizable by an infinitesimal perturbation of shared Transformer
parameters.
\end{remark}

\begin{corollary}[Fixed assigned credit budget]
\label{cor:credit-budget}
For every valid local group,
\begin{equation}
\sum_{a\neq a^*}|\Gamma(a)|
=
\gamma,
\qquad
\|\Gamma\|_1
=
2\gamma.
\end{equation}
Thus the assigned negative raw credit mass is invariant to the number of
competing actions.
\end{corollary}

\begin{remark}
\label{rem:credit-budget}
Corollary~\ref{cor:credit-budget} concerns the raw credit assignment in
Eq.~\ref{eq:8}. Action-dependent policy ratios, clipping, and shared
policy parameters generally destroy the zero-sum structure at the
surrogate-value or parameter-gradient level.
\end{remark}

\subsection{Stability of Length-Normalized Recovery Policy Ratios}
\label{app:theory-ratio}

A recovery action starting at depth $d$ is $a=y^*_{d:D}$ and has length
$L_d=D-d+1$. Recovery lengths therefore vary with the recovery depth. For
one fixed recovery action, write $L=L_d$ and
$a=(a_1,\ldots,a_L)$.

Define the token-level conditional policy ratio
\begin{equation}
r_k
=
\frac{
\pi_\theta(a_k\mid x,a_{<k})
}{
\pi_{\theta_{\mathrm{old}}}(a_k\mid x,a_{<k})
},
\qquad
k=1,\ldots,L.
\end{equation}
The ordinary sequence likelihood ratio is
$\rho_{\mathrm{raw}}
=\pi_\theta(a\mid x)/\pi_{\theta_{\mathrm{old}}}(a\mid x)
=\prod_{k=1}^{L}r_k$.
DG-HCA uses the length-normalized policy ratio
\begin{equation}
\rho_{\mathrm{DG}}
=
\exp\left[
\frac{1}{L}
\log
\frac{
\pi_\theta(a\mid x)
}{
\pi_{\theta_{\mathrm{old}}}(a\mid x)
}
\right].
\end{equation}
For $L>1$, $\rho_{\mathrm{DG}}$ is a geometric-mean policy ratio rather
than the ordinary sequence likelihood ratio.

\begin{lemma}[Geometric-mean contraction of the length-normalized policy ratio]
\label{lem:ratio-contraction}
For any recovery action of length $L\ge1$,
\begin{equation}
\rho_{\mathrm{DG}}
=
\left(
\prod_{k=1}^{L}r_k
\right)^{1/L}
=
\rho_{\mathrm{raw}}^{1/L}.
\end{equation}
Consequently:

\paragraph{Geometric-mean bound.}
\begin{equation}
\min_k r_k
\le
\rho_{\mathrm{DG}}
\le
\max_k r_k.
\end{equation}

\paragraph{Conditional log-ratio variance scaling.}
Conditioned on a fixed action length $L$, whenever the variance exists,
\begin{equation}
\operatorname{Var}
\left[
\log\rho_{\mathrm{DG}}\mid L
\right]
=
\frac{1}{L^2}
\operatorname{Var}
\left[
\log\rho_{\mathrm{raw}}\mid L
\right].
\end{equation}

\paragraph{Clipping-event containment.}
Let $C_\epsilon=[1-\epsilon,1+\epsilon]$. Then, for every $L\ge1$,
\begin{equation}
\left\{
\rho_{\mathrm{DG}}\notin C_\epsilon
\right\}
\subseteq
\left\{
\rho_{\mathrm{raw}}\notin C_\epsilon
\right\}.
\end{equation}

\paragraph{Token-level ratio-interval inheritance.}
If $r_k\in C_\epsilon$ for every $k$, then
$\rho_{\mathrm{DG}}\in C_\epsilon$, while
\begin{equation}
\rho_{\mathrm{raw}}
\in
\left[
(1-\epsilon)^L,
(1+\epsilon)^L
\right].
\end{equation}
\end{lemma}

\begin{proof}
Autoregressive factorization gives
$\pi_\theta(a\mid x)/\pi_{\theta_{\mathrm{old}}}(a\mid x)
=\prod_{k=1}^{L}r_k$, which yields
\begin{equation}
\rho_{\mathrm{DG}}
=
\left(
\prod_{k=1}^{L}r_k
\right)^{1/L}
=
\rho_{\mathrm{raw}}^{1/L}.
\end{equation}
The geometric-mean bound follows immediately.

For fixed $L$,
$\log\rho_{\mathrm{DG}}=(1/L)\log\rho_{\mathrm{raw}}$, giving the
conditional variance identity without any independence assumption among
the token-level ratios.

For clipping-event containment, $x^{1/L}$ moves every positive $x$ toward
one: if $x\ge1$, then $1\le x^{1/L}\le x$, while if $0<x\le1$, then
$x\le x^{1/L}\le1$. Thus $x\in C_\epsilon$ implies
$x^{1/L}\in C_\epsilon$, and the event containment follows by
contraposition.

Finally, if every $r_k\in C_\epsilon$, their geometric mean belongs to
$C_\epsilon$. Multiplying the token-wise bounds gives the stated interval
for $\rho_{\mathrm{raw}}$.
\end{proof}

\begin{remark}[Variable recovery lengths]
\label{rem:variable-recovery-length}
Although $L$ is fixed within each application of
Lemma~\ref{lem:ratio-contraction}, it varies across recovery depths through
$L_d=D-d+1$. The normalization satisfies
\begin{equation}
\log\rho_{\mathrm{DG}}
=
\frac{1}{L}
\sum_{k=1}^{L}\log r_k,
\end{equation}
so actions of different lengths are represented by an average per-token
log-ratio instead of a product whose scale accumulates with length. This
normalization does not imply identical distributions or variances across
different values of $L$.

If recovery lengths vary across samples, the unconditional variance does
not follow a single $1/L^2$ scaling law. By the law of total variance,
\begin{equation}
\begin{aligned}
\operatorname{Var}(\log\rho_{\mathrm{DG}})
&=
\mathbb E\!\left[
\frac{1}{L^2}
\operatorname{Var}(\log\rho_{\mathrm{raw}}\mid L)
\right]\\
&\quad+
\operatorname{Var}\!\left(
\frac{1}{L}
\mathbb E[\log\rho_{\mathrm{raw}}\mid L]
\right).
\end{aligned}
\end{equation}

The recovery weight
$\lambda_{g,d}=\sum_{r=d}^{D}\lambda_r$ aggregates the base weights of the
hierarchy levels represented by a multi-token recovery suffix. It is
complementary to the ratio normalization and is not used as a variance
correction for $\rho_{\mathrm{DG}}$.
\end{remark}

\begin{remark}[Single-token case]
When $L=1$,
$\rho_{\mathrm{DG}}=\rho_{\mathrm{raw}}=r_1$. The variance scaling factor
is one, clipping-event containment becomes equality, and the interval
statement reduces to the standard single-token case.
\end{remark}

\paragraph{Credit magnitude bounds.}
Since $0\le e_{g,d}\le1$,
\begin{equation}
A_{\max}w_{\min}
\le
\gamma_{g,d}
\le
A_{\max}w_{\max}.
\end{equation}

\paragraph{Summary.}
Theorem~\ref{thm:bounded-refinement} characterizes the ranking-driven
reasoning reward as the single-target NDCG signal plus a bounded
valid-miss refinement and an invalidity penalty.
Theorem~\ref{thm:informativeness} shows that hierarchical SID credit can
provide supervision when trajectory-level group contrast vanishes, with
strict expansion under an explicit witness-existence condition.
Theorem~\ref{thm:global-sign} establishes coordinate-wise sign stability
of the clipped SID surrogate, and
Proposition~\ref{prop:local-contrastive} identifies its local centered
target-versus-competitor geometry. Finally,
Lemma~\ref{lem:ratio-contraction} characterizes the geometric-mean
normalization used for recovery actions and its behavior under variable
action lengths.

\section{Discussions}
\subsection{Why Does Beam Evidence Switch at $p_g=D-1$?}
\label{app:evidence-switching}

DG-HCA uses the rank evidence $\omega(r_{g,p_g})$ when
$1\le p_g\le D-2$, while switching to the aggregate prefix support
$q_{g,D-1}$ when $p_g=D-1$. This distinction follows from a structural
change in the remaining search space rather than from a depth-specific
heuristic.

Let
\(\mathcal S_{g,p}
=
\left\{
j:
\tilde y_{g,j,1:p}
=
y^*_{1:p}
\right\}\)
denote the set of Beam candidates that share the target prefix
$y^*_{1:p}$. We further define the set of distinct actions immediately
following this prefix as
\(
\mathcal Z_{g,p}
=
\operatorname{Unique}
\left\{
\tilde y_{g,j,p+1}
:
j\in\mathcal S_{g,p}
\right\}.
\)
When $p\le D-2$, at least two SID levels remain after the covered target
prefix. Two different Beam candidates may therefore take the same action
at depth $p+1$ and differ only at deeper levels. In particular, it is
possible to have
\begin{equation}
\tilde y_{g,j_1,p+1}
=
\tilde y_{g,j_2,p+1},
\qquad
\tilde y_{g,j_1}
\neq
\tilde y_{g,j_2}.
\end{equation}
Hence the mapping from supporting Beam candidates to frontier actions can
be many-to-one, which gives
\(|\mathcal Z_{g,p}|
\le
|\mathcal S_{g,p}|,\)
with strict inequality possible.

This observation implies that the number of Beam candidates supporting
$y^*_{1:p}$ may also reflect downstream branching after the recovery
frontier. Consequently, candidate multiplicity does not directly measure
the strength of the local recovery decision when multiple SID levels
remain. For all cases satisfying
\(1\le p_g\le D-2,\)
we therefore use
\(e_{g,p_g+1}
=
\omega(r_{g,p_g}),\)
which measures the ranking quality of the strongest Beam path reaching
the deepest covered target prefix. The same form can be used throughout
this interval because downstream branching remains possible whenever the
recovery suffix contains at least two SID levels.

The structure changes when $p_g=D-1$. Every supporting candidate then has
the form
\(\tilde y_{g,j}
=
\left(
y^*_{1:D-1},
\tilde y_{g,j,D}
\right).\)
No deeper SID level remains. If duplicate SIDs are removed from the Beam,
two distinct candidates sharing $y^*_{1:D-1}$ must correspond to distinct
final-level actions. Therefore,
\(|\mathcal Z_{g,D-1}|
=
|\mathcal S_{g,D-1}|.\)
In this case, candidate multiplicity is no longer affected by deeper
branching and directly reflects the local search support under the same
target parent state. This motivates replacing the best-path evidence with
the aggregate prefix support
\(e_{g,D}
=
q_{g,D-1},\)
which combines the coverage of the target prefix with the ranking quality
of its supporting candidates.

Therefore, $p_g=D-1$ forms a natural structural boundary. Before this
point, recovery remains a multi-level decision and Beam multiplicity may
be influenced by downstream search expansion. At $p_g=D-1$, recovery
reduces to a single SID decision and the supporting candidates become
directly comparable at the local action level. The evidence rule is
changed accordingly to match the information exposed by Beam Search.

\subsection{Why Does SID Credit Use a Zero-Sum Assignment?}
\label{app:zero-sum-credit}

The zero-sum design of SID-level credit is mainly intended to control the
supervision scale across local action groups of different sizes. Consider
a valid local action group with
\(K = |\mathcal A_{g,d}| \ge 2,\)
target action $a^*$, and credit magnitude $\gamma>0$. DG-HCA assigns
\(\Gamma(a^*)=\gamma,\)
while the remaining $K-1$ competing actions equally share a total negative
credit of the same magnitude,
\begin{equation}
    \Gamma(a)
=
-\frac{\gamma}{K-1},
\qquad
a\neq a^*.
\end{equation}

This construction keeps the total negative credit independent of the
number of competing actions. As shown in Corollary~\ref{cor:credit-budget},
\begin{equation}
\sum_{a\neq a^*}
|\Gamma(a)|
=
\gamma,
\qquad
\|\Gamma\|_1
=
2\gamma.
\end{equation}
Hence, local action groups with different numbers of Beam competitors
receive raw credit budgets on the same scale.

This property is particularly relevant for Beam-based local optimization.
The size of a local action group is affected not only by the underlying
SID decision, but also by how many alternatives are explored by Beam
Search under the corresponding parent state. If every competing action
were assigned a fixed negative credit with the same magnitude, groups
containing more competitors would naturally accumulate stronger negative
supervision. In that case, the optimization strength would depend partly
on the number of explored branches rather than on the quality of the local
SID decision. The zero-sum assignment removes this dependence by fixing
the total positive and negative credit budget within each local group.

The same construction also induces a centered local contrastive structure.
Proposition~\ref{prop:local-contrastive} shows that, in a sufficiently
small neighborhood of the old policy, the local SID surrogate admits the
first-order expansion
\begin{equation}
J_{g,d}(s)
=
\gamma
\left[
s_{a^*}
-
\frac{1}{K-1}
\sum_{a\neq a^*}
s_a
\right]
+
O(\|s\|^2).
\end{equation}
Therefore, the local update favors the target action relative to the
average competing action, rather than accumulating an increasingly large
penalty as the number of competitors grows. This is consistent with the
local SID decision perspective of DG-HCA, where actions sharing the same
target parent are compared according to their relative preference.

From this perspective, the zero-sum assignment serves two complementary
purposes. First, it normalizes the credit budget across local action groups
and prevents groups with more Beam branches from receiving
disproportionately strong negative supervision. Second, it yields a
centered target-versus-competitor objective whose first-order behavior
depends on the relative separation between the target action and the mean
competitor.

The zero-sum property applies to the raw SID credit assignment itself.
After entering policy optimization, different actions have different
policy ratios and are jointly affected by clipping and shared model
parameters. Therefore, the surrogate values and parameter gradients are
not required to preserve an exact zero-sum relation, as discussed in
Remark~\ref{rem:credit-budget}.

\subsection{How Does Skipping Stage~2 Reasoning GRPO Affect Model Performance?}
We employ Stage~2 Reasoning GRPO as a key step in eliciting task-relevant reasoning. Through rapid convergence, this stage yields a checkpoint with preliminary reasoning capabilities for the downstream task, providing an initialization for subsequent training. However, bypassing Stage~2 and applying Stage~3 DG-HCA directly to the Stage~1 checkpoint leads to a decline in model performance. A plausible explanation is that the Chain-of-Thought (CoT) reasoning learned in Stage~1 is not yet sufficiently aligned with the final SID ranking, while the reward in Stage~3 depends on the Beam Search outputs induced by this reasoning.

These observations suggest that Stage~2 primarily provides a reasoning-policy initialization suitable for Hierarchical Credit Assignment. In contrast, Stage~3 is better suited to refining reasoning trajectories that already contain target-relevant evidence than to establishing fully developed CoT reasoning capabilities from a standard Supervised Fine-Tuning (SFT) policy.

\begin{table}[htbp]
    \centering
    \caption{\textbf{Effect of Stage~2 Reasoning GRPO.} We compare the full training pipeline with a variant that skips Stage~2 Reasoning GRPO and directly applies Stage~3 DG-HCA after Stage~1.}
    \label{tab:results}
    \begin{tabular}{l|ccccc}
        \toprule
        Dataset &  R@5 & N@5 & R@10 & N@10 \\
        \midrule
        \multirow{1}{*}{Office}
            & 0.1307 &  0.1060 & 0.1545 & 0.1138 \\
        \midrule
        \multirow{1}{*}{Industrial}
             & 0.1052 &  0.0826 & 0.1306 &  0.0907 \\
        \midrule
        \multirow{1}{*}{Games}
             &  0.0532 &  0.0354 &  0.0892 &  0.0470 \\
        \bottomrule
    \end{tabular}
\end{table}

\section{Notation}
\label{app:notation}
See Table~\ref{tab:notation-core}.

\begin{table}[h]
\centering
\small
\caption{Core notation used in the paper.}
\label{tab:notation-core}
\scriptsize 
\renewcommand{\arraystretch}{1.10}
\begin{tabularx}{\columnwidth}{@{}lX@{}}
\toprule
\textbf{Symbol} & \textbf{Definition} \\
\midrule

$n,d,g,j$
& Indices of the training instance, SID hierarchy level, rollout for the
same instance, and ranked Beam candidate, respectively. \\

$D$
& Number of hierarchical levels in an SID. \\

$\mathcal H$
& User interaction history of the current training instance. \\

$y^*=(y_1^*,\ldots,y_D^*)$
& Target SID of the current training instance. \\

$\tau_g$ / $G$
& The $g$-th reasoning trajectory / number of trajectories sampled for the
same user history. \\

$\pi_\theta,\pi_{\theta_{\mathrm{old}}},\pi_{\mathrm{ref}}$
& Current policy, old policy used for rollout generation and Beam Search,
and reference policy used for KL regularization. \\

$\mathcal B_g$ / $B_g$ / $B$
& Ranked Beam list for trajectory $g$ / number of returned Beam candidates,
$B_g=|\mathcal B_g|$ / maximum Beam width. \\

$\tilde y_{g,j}$
& Candidate SID ranked at position $j$ in $\mathcal B_g$. \\

$\omega(r)$
& Rank discount, $\omega(r)=1/\log_2(r+1)$. \\

$m(\tilde y,y^*)$
& Length of the longest common prefix between candidate $\tilde y$ and
target SID $y^*$. \\

$\psi(\tilde y,y^*)$
& Hierarchical prefix score of a non-exact candidate. \\

$R_{\mathrm{inv}}$
& Reward assigned to an invalid reasoning trajectory, with
$R_{\mathrm{inv}}<0$. \\

$R_g$ / $A_g$
& Ranking-driven CoT reward for trajectory $g$ / corresponding
group-normalized CoT advantage in Stage~3. \\

$\mu_R$ / $\sigma_R$
& Mean / standard deviation of the trajectory rewards in the rollout group. \\

$\varepsilon_R$
& Positive numerical stabilizer used in the group-normalized CoT advantage. \\

$p_g$
& Deepest target-prefix depth covered by the Beam of trajectory $g$. \\

$\mathcal A_{g,d}$ / $a_{g,d}^*$
& Local SID action group at depth $d$ / target action in that group. \\

$r_{g,d}$
& Highest Beam rank at which the target prefix $y^*_{1:d}$ appears. \\

$\mathcal S_{g,h}$ / $n_{g,h}$
& Set / number of Beam candidates supporting target prefix $y^*_{1:h}$. \\

$q_{g,h}$
& Prefix-support score computed from the coverage and ranking quality of
$\mathcal S_{g,h}$. \\

$\kappa$
& Positive saturation parameter in the prefix-support score. \\

$e_{g,d}$ / $\gamma_{g,d}$
& Beam evidence at depth $d$ / corresponding SID-credit magnitude. \\

$A_{\max},w_{\min},w_{\max}$
& Hyperparameters controlling the range of the SID-credit magnitude. \\

$\Gamma_{g,d}(a)$
& SID credit assigned to action $a\in\mathcal A_{g,d}$. \\

$x_{g,d}$
& Conditioning context for the SID action at depth $d$,
$x_{g,d}=(\mathcal H,\tau_g,y^*_{<d})$. \\

$\ell_\theta(a\mid x)$
& Length-normalized log-probability of SID action $a$ under policy
$\pi_\theta$. \\

$\rho_{g,t}$
& Token-level policy ratio for the $t$-th CoT token of trajectory $g$. \\

$\rho_{g,d}(a)$
& Length-normalized policy ratio for SID action $a$ at depth $d$. \\

$\bar\rho$
& Clipped policy ratio,
$\bar\rho=\operatorname{clip}(\rho,1-\epsilon,1+\epsilon)$. \\

$\epsilon$
& Clipping threshold used in the policy surrogate. \\

$\Phi(\rho,A)$
& Clipped surrogate function used for positive and negative credit. \\

$\mathcal V_g$
& Set of starting depths of valid SID action groups for trajectory $g$. \\

$\lambda_d$ / $\lambda_{g,d}$
& Base weight for hierarchy depth $d$ / effective weight assigned to the
local SID action group. \\

$\eta$
& Relative weight of the SID-level branch in the Stage~3 objective. \\

$\beta_{\mathrm{KL}}$
& Weight of KL regularization toward the reference policy. \\

$\mathcal L_{\mathrm{DG\text{-}HCA}}$
& Joint optimization objective of Stage~3. \\

$N_B$
& Per-instance single-target retrieval score, equal to
$\mathrm{NDCG}@B$ when there is one relevant target item. \\

$R_B$
& Random variable corresponding to the raw ranking-driven reasoning reward. \\

$\mathsf H,\mathsf M,\mathsf I$
& Events of a valid exact Top-$B$ hit, a valid miss, and an invalid
reasoning trajectory, respectively. \\

$\delta_B$
& Upper bound on the valid-miss reward,
$\delta_B=\omega(B)/2$. \\

$\alpha$
& Magnitude of the invalid-trajectory penalty,
$\alpha=-R_{\mathrm{inv}}>0$. \\

$J_R(\pi)$ / $J_N(\pi)$
& Expected ranking-driven reward / expected single-target retrieval score
under policy $\pi$. \\

$S(\pi)$
& Expected auxiliary reward contributed by valid misses. \\

$p_{\mathrm{inv}}(\pi)$
& Probability that a reasoning trajectory sampled under $\pi$ is invalid. \\

$\xi$ / $\Pi_\xi$
& Invalid-trajectory probability tolerance / restricted policy class
$\{\pi\in\Pi:p_{\mathrm{inv}}(\pi)\le\xi\}$. \\

$J_N^*$ / $\pi_R$
& Best expected retrieval score over $\Pi_\xi$ / a policy maximizing
$J_R$ over $\Pi_\xi$. \\
$s_a$
& Local log-ratio coordinate,
$s_a=\ell_\theta(a\mid x)-\ell_{\theta_{\mathrm{old}}}(a\mid x)$. \\

$J_{g,d}(s)$
& Local SID maximization surrogate expressed in the score coordinates $s$. \\

$L_d$
& Length of a recovery suffix starting at depth $d$,
$L_d=D-d+1$. \\

$r_k$
& Token-level conditional policy ratio for the $k$-th token of a recovery
action. \\

$\rho_{\mathrm{raw}}$ / $\rho_{\mathrm{DG}}$
& Ordinary sequence likelihood ratio / length-normalized recovery policy
ratio. \\

$C_\epsilon$
& Clipping interval $[1-\epsilon,1+\epsilon]$. \\

\bottomrule
\end{tabularx}
\end{table}

\section{Case Study}
\begin{figure}[htbp]

\centering

\includegraphics[width=\linewidth]{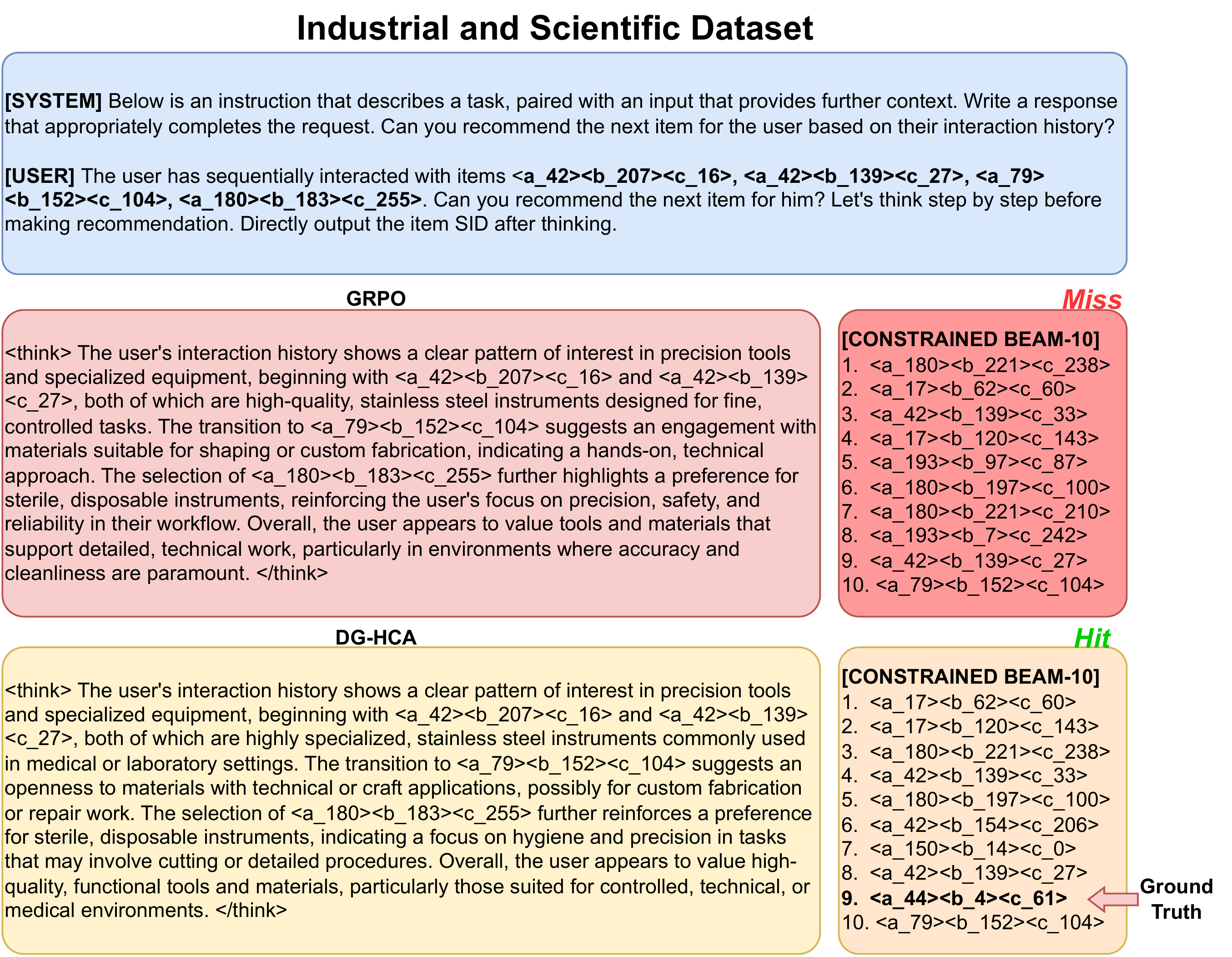}
\caption{Comparison of outcomes between DG-HCA and GRPO on Industrial and Scientific test set.
}
\label{fig:case1}
\end{figure}

\begin{figure}[htbp]

\centering
\includegraphics[width=\linewidth]{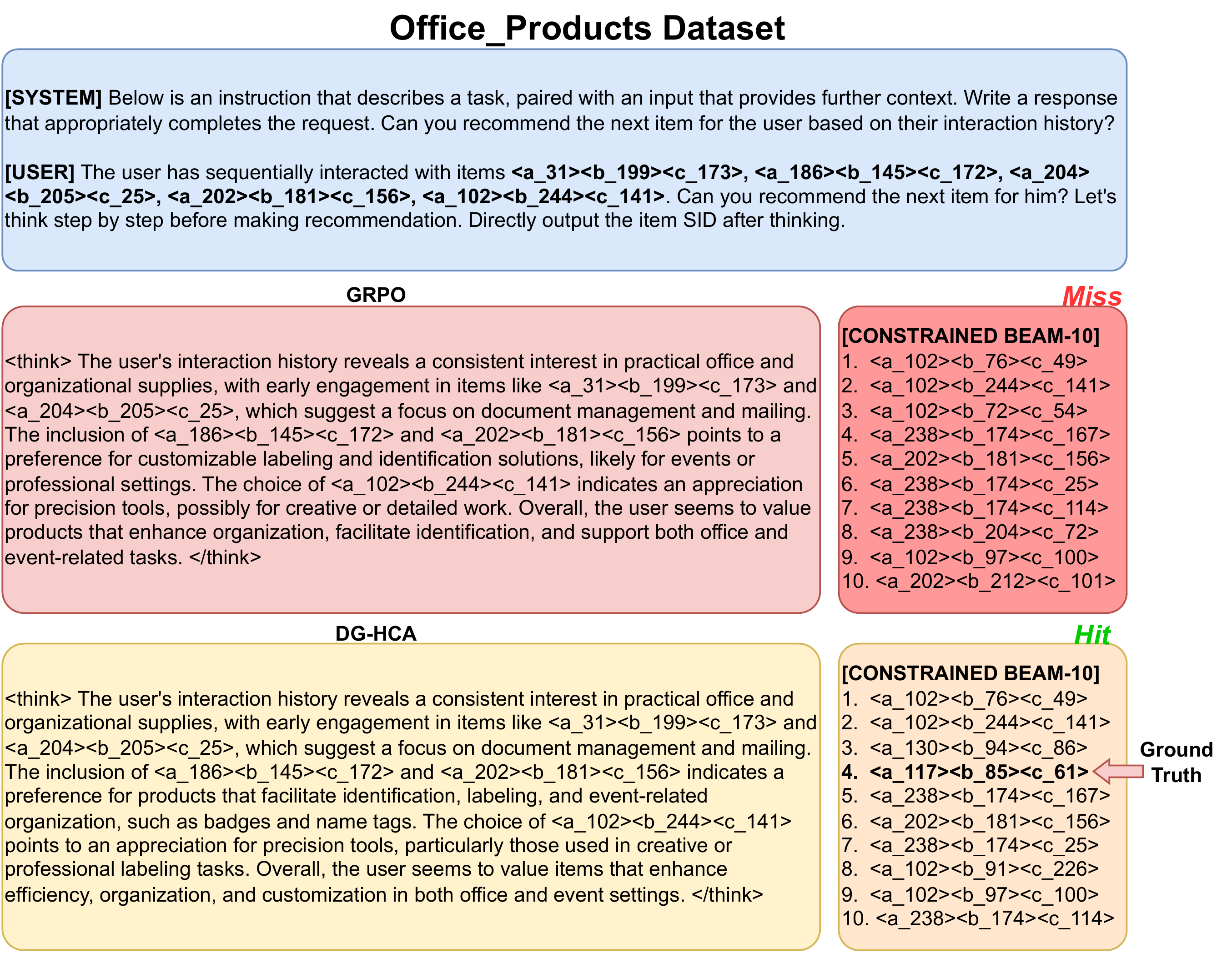}
\caption{Comparison of outcomes between DG-HCA and GRPO on Office Products test set.}
\label{fig:case2}
\end{figure}

\begin{figure}[htbp]
\centering
\includegraphics[width=\linewidth]{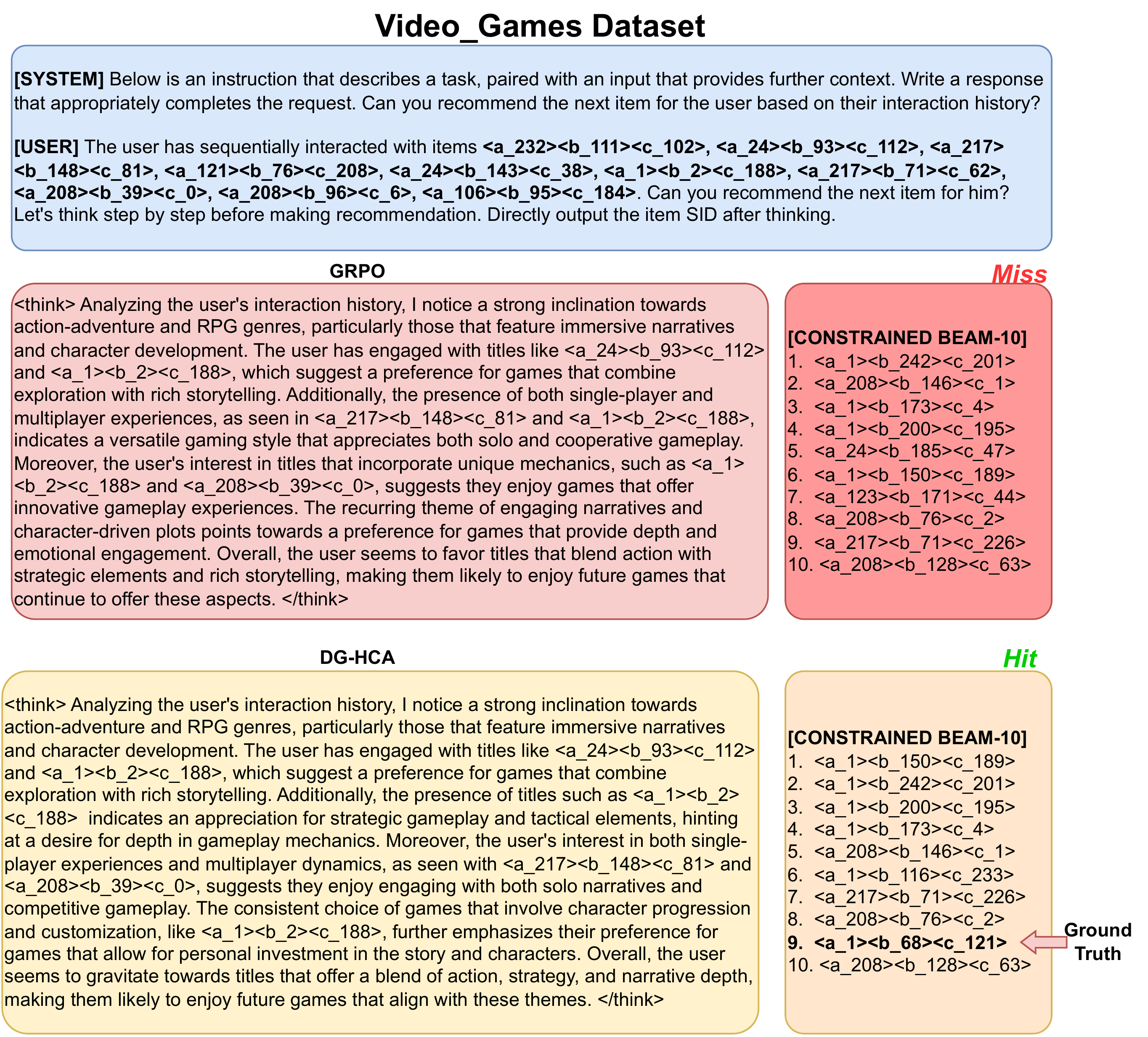}
\caption{Comparison of outcomes between DG-HCA and GRPO on Video Games test set.}
\label{fig:case3}
\end{figure}

See Figure~\ref{fig:case1}, Figure~\ref{fig:case2}, and Figure~\ref{fig:case3}.

\end{document}